\documentclass[twocolumn,prl,superscriptaddress,amsmath,amssymb,nofootinbib]{revtex4-2}
\usepackage{graphicx}
\usepackage{color}
\usepackage{bm}

\definecolor{darkblue}{rgb}{0,0,0.6}
\definecolor{darkred}{rgb}{0.6,0,0}
\usepackage[colorlinks=true,urlcolor=darkblue,citecolor=darkblue,linkcolor=darkred]{hyperref}

\newcommand{\dd}{\mathrm{d}}
\newcommand{\ex}[1]{\mathrm{e}^{#1}}
\newcommand{\kB}{k_\mathrm{B}}
\newcommand{\Ocal}{\mathcal{O}}
\newcommand{\Acal}{\mathcal{A}}

\begin{document}

\title{Exact non-Gaussian charge fluctuations of confined electrolytes}

\author{Pierre Illien}
\email{pierre.illien@sorbonne-universite.fr}
\affiliation{Sorbonne Universit\'e, CNRS, Physicochimie des \'Electrolytes et Nanosyst\`emes Interfaciaux (PHENIX), 4 place Jussieu, 75005 Paris, France}
\author{David T. Limmer}
\affiliation{Department of Chemistry, University of California, Berkeley, California 94720, USA}
\affiliation{Kavli Energy NanoScience Institute, Berkeley, California 94720, USA}
\affiliation{Materials Sciences Division, Lawrence Berkeley National Laboratory, Berkeley, California 94720, USA}
\author{Benjamin Rotenberg}
\affiliation{Sorbonne Universit\'e, CNRS, Physicochimie des \'Electrolytes et Nanosyst\`emes Interfaciaux (PHENIX), 4 place Jussieu, 75005 Paris, France}
\affiliation{R\'eseau sur le Stockage \'Electrochimique de l'\'Energie (RS2E), FR CNRS 3459, 80039 Amiens Cedex, France}

\date{\today}

\begin{abstract}
In nanoscale electrolytic capacitors, only a few ions store the charge, and non-Gaussian fluctuations are the rule rather than the exception. Here, we determine the full statistics of the time-integrated electrode charge for a dilute electrolyte between blocking electrodes, starting from the stochastic Poisson--Nernst--Planck equations in the weak-noise limit. We show that the cumulant generating function follows from a variational principle: a rare value of the charge is sustained by the minimal dissipation needed to hold an atypical ionic profile against its relaxation. This yields the variance and the fourth cumulant exactly for any ratio $\kappa L$ of the cell size to the Debye length, as well as the full large deviations of thin and thick cells. The fourth cumulant changes sign at $\kappa L\simeq3.75$, as confirmed by Brownian dynamics simulations: in thick cells, the bulk acts as a reservoir of counterions for the double layers, and the tails become heavier than Gaussian. Non-Gaussian charge fluctuations thus probe the nonlinear dynamics of the double layers without applying a voltage.
\end{abstract}

\maketitle

\textit{Introduction.}---The charge stored in an electrolytic capacitor fluctuates, even at equilibrium. Its variance gives the capacitance, and its dynamics the impedance of the cell, through fluctuation--dissipation relations. For instance, at low frequency, the charge noise of an electrolyte between blocking electrodes is the Johnson--Nyquist noise of an RC circuit~\cite{Johnson1928,Nyquist1928}. Such relations are now routinely exploited in molecular simulations at constant potential, to compute capacitances and admittances from the equilibrium fluctuations of the electrode charge~\cite{Limmer2013,Scalfi2020,Desmarchelier2026,Pireddu2023}. Complementary molecular approaches based on dynamical large deviation theory have related non-Gaussian fluctuations of ionic currents to the nonlinear conductivity of electrolytes \cite{Lesnicki2020,Lesnicki2021,Limmer2021}.
In macroscopic devices, these fluctuations can usually be assumed to be Gaussian. However, in nanoscale systems (nanoelectrodes, nanogaps, nanopores, or the simulation boxes themselves~\cite{Schoch2008,Bocquet2010,Kavokine2021}), only tens to thousands of ions are involved, and deviations from Gaussian statistics are expected, as for the full counting statistics of charge transfer in mesoscopic conductors~\cite{Levitov1993}. What controls non-Gaussian charge fluctuations, and what they reveal about the electrolyte, is largely unknown.

\begin{figure}[!b]
	\centering
	\includegraphics[width=\columnwidth]{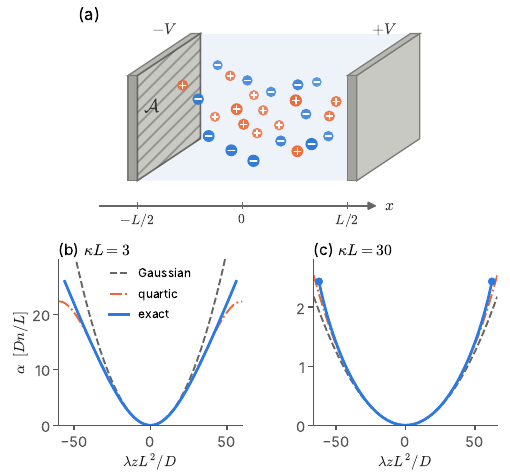}
	\caption{(a) Electrolyte between two blocking electrodes of area $\Acal$, located at $x=\pm L/2$ and held at potentials $\pm V$. (b,c) Scaled cumulant generating function of the time-integrated charge for $\kappa L=3$ and 30 ($V=0$): numerical solution of Eqs.~\eqref{eq_EL1}-\eqref{eq_EL2} (solid lines), Gaussian approximation $\frac{1}{2}K_2\lambda^2$ (dashed), and quartic approximation $\frac{1}{2}K_2\lambda^2+\frac{1}{24}K_4\lambda^4$ [Eqs.~\eqref{eq_K}-\eqref{eq_K4}, dash-dotted]. (c) Dots: largest tilt for which a stationary solution exists.}
	\label{fig_sketch}
\end{figure}

From the theoretical perspective, describing analytically the fluctuations of electrolytes is a prominent challenge, essentially because of the long-range nature of the electrostatic interactions. Linearizing the stochastic density functional theory of ions around a uniform state, i.e. a fluctuating Debye--H\"uckel theory, has given transport coefficients and correlations in bulk electrolytes~\cite{Demery2016,Avni2022a,Avni2022,HoangNgocMinh2023,Bernard2023a,Bonneau2023,Bonneau2024,Berthoumieux2024a,Demery2026,Robin2024,Illien2024e,Mahdisoltani2021a,Mahdisoltani2021c,Bonneau2025}. By construction, however, it is restricted to Gaussian fluctuations, and to bulk geometries. Analytical results beyond these limits remain very scarce~\cite{LeBon2025}: elucidating the non-Gaussian statistics of confined electrolytes requires the resolution of a nonlinear problem, and the loss of translational invariance due to the presence of blocking walls raises technical challenges.

Here, we go beyond the Gaussian level and determine the full statistics of the time-integrated charge $Q_\tau$ of a capacitor made of a dilute electrolyte between two blocking electrodes. Starting from the stochastic Poisson--Nernst--Planck (PNP) equations~\cite{Dean1996,Kawasaki1994,Dean2014a,Dean2016,Peraud2016}, we use a saddle-point approach in the weak-noise limit, in the spirit of macroscopic fluctuation theory (MFT)~\cite{Derrida2007,Derrida2011,Bertini2015,Krapivsky2014,Krapivsky2015a,Dandekar2023,Dandekar2024a}. A similar weak-noise approach was recently applied to the ionic current through an open channel connected to reservoirs, where non-Gaussian statistics most prominently arise from the applied bias~\cite{Farhadi2025}. Here, we consider blocking electrodes: the numbers of ions are conserved, and the statistics are non-Gaussian even at equilibrium. We first show that, for any time-integrated observable of the ionic densities, the scaled cumulant generating function (SCGF) follows from a variational principle with a transparent physical meaning: an atypical density profile is sustained by the noise against its relaxation. For the electrode charge, this yields the variance and the fourth cumulant exactly for any ratio $\kappa L$ between the size of the cell $L$ and the Debye screening length $\kappa^{-1}$. The fourth cumulant changes sign at $\kappa L\simeq3.75$, a prediction that we confirm by Brownian dynamics simulations. Remarkably, this crossover differs from that of the instantaneous charge, which occurs at $\kappa L\simeq5.70$: the dynamics of the electrolyte reverses the nature of the tails of the charge distribution in between.

\textit{Model.}---We consider an electrolyte of $N_i$ ions of species $i$ (charges $z_i$, diffusion coefficients $D_i$) between two parallel electrodes at $x=\pm L/2$, of area $\Acal$, held at potentials $\pm V$ (Fig.~\ref{fig_sketch}(a)). The densities $\rho_i(x,t)$, averaged over the transverse directions, obey the one-dimensional equations
\begin{equation}
    \partial_t\rho_i = -\partial_x j_i,\qquad j_i=-D_i\left(\partial_x\rho_i+\beta z_i\rho_i\partial_x\varphi\right)+\xi_i,
    \label{eq_spnp}
\end{equation}
where $\xi_i$ are Gaussian white noises of variance $\langle\xi_i(x,t)\xi_j(x',t')\rangle=(2D_i\rho_i/\Acal)\,\delta_{ij}\delta(x-x')\delta(t-t')$, and the potential solves Poisson's equation $-\varepsilon\partial_x^2\varphi=\sum_iz_i\rho_i$ with $\varphi(\pm L/2)=\pm V$, and where $\varepsilon$ is the solvent dielectric permittivity \cite{Jackson1998}. The electrodes are impermeable, $j_i(\pm L/2,t)=0$. We consider a time-integrated observable
\begin{equation}
    \Ocal_\tau=\int_0^\tau\dd t\;\Ocal[\rho_+(\cdot,t),\rho_-(\cdot,t)],
    \label{eq_O}
\end{equation}
where $\Ocal$ is any functional of the instantaneous profiles, proportional to $\Acal$: we write $\Ocal=\Acal\,\Omega$, where $\Omega$ is the observable per unit area. Its cumulants are extensive in both $\Acal$ and $\tau$: $\ln\langle\ex{\lambda\Ocal_\tau}\rangle\simeq\Acal\tau\,\alpha(\lambda)$ when $\Acal$ and $\tau \to\infty$. This relation  introduces the scaled cumulant generating function  per unit area $\alpha(\lambda)$, and we define the cumulants of $\mathcal{O}_\tau$ through $K_n\equiv\lim_{\Acal,\tau\to\infty}{\langle\Ocal_\tau^n\rangle_c}/(\Acal\tau)=\alpha^{(n)}(0)$, where the subscript `c' denotes connected correlation functions. For a centered variable, the cumulants are then generated by the expansion $\alpha(\lambda)=_{\lambda\to0}\frac{1}{2}K_2\lambda^2+\frac{1}{24}K_4\lambda^4+\dots$
The parameter $\lambda$, conjugate to $\Ocal_\tau$, is called the tilt, as the factor $\ex{\lambda\Ocal_\tau}$ reweights the trajectories and effectively tilts the potential landscape seen by the ions~\cite{JackSollich2010,Chetrite2015}. The charge of the positive electrode is of this form: by Gauss' theorem, and after subtraction of the contribution of the bare capacitor, $Q=-\frac{\Acal}{L}\int\dd x\,x\,\rho_c$, where $\rho_c=\sum_iz_i\rho_i$ is the charge density. The charge of the electrode is thus given by the dipole moment of the ionic charge distribution, and it is a linear functional of the densities.

\textit{Variational principle.}---Writing the dynamics \eqref{eq_spnp} as a path integral over the densities and conjugate fields $\hat\rho_i$~\cite{Martin1973,Janssen1976,DeDominicis1978b}, the generating function reads $\langle\ex{\lambda\Ocal_\tau}\rangle=\int\mathcal{D}\rho_\pm\,\mathcal{D}\hat\rho_\pm\,\ex{-\Acal(S-\lambda\int\dd t\,\Omega)}$, with
\begin{equation}
    S=\sum_i\int\dd t\,\dd x\left[\hat\rho_i\partial_t\rho_i+D_i\hat\rho_i'(\rho_i'+\beta z_i\rho_i\varphi')-D_i\rho_i\hat\rho_i'^2\right],
    \label{eq_action}
\end{equation}
where primes denote spatial derivatives. For $\Acal\to\infty$, the integral is dominated by a saddle point $(q_i,p_i)$, solution of
\begin{align}
    \partial_tq_i &= -\left(J_i+2D_iq_ip_i'\right)',\qquad J_i\equiv -D_i\left(q_i'+\beta z_iq_i\phi'\right),\label{eq_saddle_q}\\
    \partial_tp_i &= -D_ip_i''-D_ip_i'^2+\beta D_iz_ip_i'\phi'-\beta z_i\chi-\lambda w_i,\label{eq_saddle_p}
\end{align}
with boundary conditions $p'_i(\pm L/2,t)=0$ and  $J_i(\pm L/2,t)=0$ (details are given in the Supplemental Material~\cite{SM}). In these equations, $\phi$ is the potential created by $q_i$ and solves $-\varepsilon \phi'' = \sum_j z_j q_j$ (with boundary conditions $\phi(\pm L/2)=\pm V$), while $\chi$ is the potential created by the divergence of the noise-induced charge flux, $-\varepsilon\chi''=\sum_jD_jz_j(q_jp_j')'$, with $\chi(\pm L/2)=0$.  In Eq. \eqref{eq_saddle_p},  $w_i(x,t)=\delta\Omega/\delta\rho_i(x)|_{q(\cdot,t)}$ is the only place where the observable enters.

In the long-time limit, we look for stationary paths. The total flux then vanishes everywhere: $p_i'=u_i\equiv -J_i/(2D_iq_i)$, i.e. the noise exactly compensates the deterministic relaxation of the profile. The SCGF is then given by
\begin{equation}
    \alpha(\lambda)=\max_{q}\left\{\lambda\,\Omega[q]-\sum_i\int\dd x\,\frac{J_i[q]^2}{4D_iq_i}\right\},
    \label{eq_var}
\end{equation}
where the maximum is taken over the profiles with fixed numbers of ions, $\int\dd x\,q_i=N_i/\Acal$.  Equivalently, the time average $a$ of $\Omega$ has the distribution $P(a)\simeq\ex{-\Acal\tau I(a)}$, where the rate function $I(a)$ is the Legendre transform of $\alpha$ \cite{SM}, by virtue of the G\"artner--Ellis theorem \cite{Gartner1977,Ellis1984,Touchette2009}. Eq. \eqref{eq_var} is a hydrodynamic realization of the variational control representation of dynamical large deviations \cite{Das2019}.
Its second term is the cost of holding the profile $q$ fixed against its relaxation: it reads $\beta \mathcal{P}$, where $\mathcal{P}=\frac{\kB T}{4}\sum_i\int\dd x\,J_i^2/(D_iq_i)$ is proportional to the power dissipated by the fluxes, so that the rate function $I$ is the minimal dissipation rate, in units of $\kB T$, required to sustain a given value of the observable.

For an observable linear in the densities, $\Omega=\sum_i\int\dd x\,w_i(x)\rho_i(x)$, the weights $w_i$ act as fixed external potentials, and the Euler--Lagrange equations of Eq.~\eqref{eq_var} reduce to two first-order equations per species,
\begin{align}
    q_i'&=q_i\left(2u_i-\beta z_i\phi'\right),\label{eq_EL1}\\
    D_iu_i'&=-D_iu_i^2+\beta D_iz_iu_i\phi'-\beta z_i\chi-\lambda w_i-c_i,\label{eq_EL2}
\end{align}
with $u_i(\pm L/2)=0$ and Lagrange multipliers $c_i$ fixed by $\int\dd x\, q_i=N_i/\Acal$. For the electrode charge, $w_i=-z_ix/L$; other examples of linear observables are the number of ions in a region (an indicator function) or the charge stored in a Debye layer. Eq.~\eqref{eq_var} also provides a systematic perturbative scheme: profiles exact to order $\lambda^k$ give $\alpha$ exactly to order $\lambda^{2k+1}$.

\begin{figure}[t]
    \centering
    \includegraphics[width=\columnwidth]{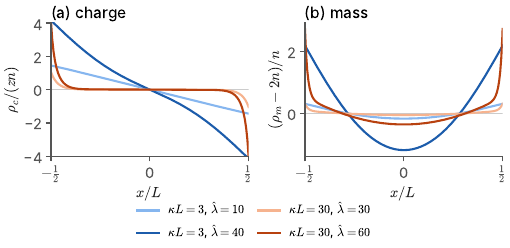}
    \caption{Charge (a) and mass (b) densities on the optimal path, for $\kappa L=3$ (blue) and $\kappa L=30$ (orange), and two values of the rescaled tilt $\hat\lambda=\lambda zL^2/D$ each.}
    \label{fig_prof}
\end{figure}

Eqs.~\eqref{eq_EL1}-\eqref{eq_EL2}, coupled to the equations for $\phi$ and $\chi$, form a nonlinear boundary-value problem, which has no closed-form solution in general. We solve it numerically~\cite{SM}: for the electrode charge of a symmetric electrolyte (defined below), this gives the SCGF for any tilt [Fig.~\ref{fig_sketch}(b,c)], together with the optimal densities $q_\pm$, hence the charge and mass densities $\rho_c=z(q_+-q_-)$ and $\rho_m=q_++q_-$ on the optimal path (Fig.~\ref{fig_prof}). In the rest of this Letter, we obtain analytical results in limiting cases: an expansion in $\lambda$ gives the second and fourth cumulants of the charge for any $\kappa L$, and the full SCGF is obtained explicitly in thin and thick cells.

\begin{figure}[t]
    \centering
    \includegraphics[width=\columnwidth]{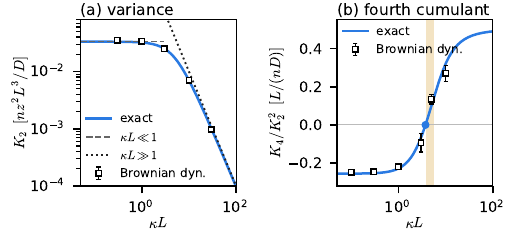}
    \caption{(a) Variance of the time-integrated charge, $K_2$, as a function of $\kappa L$: exact result [Eq.~\eqref{eq_K}], limits of thin and thick cells, and Brownian dynamics (open symbols, $N=500$ ions per species, 1500 for $\kappa L=30$). (b) Normalized fourth cumulant $K_4/K_2^2$: exact result [Eqs.~\eqref{eq_K}-\eqref{eq_K4}] and Brownian dynamics of the one-dimensional model (open symbols; average over $N$ for $\kappa L\leq5$, extrapolation $N\to\infty$ for $\kappa L=10$). Dot: change of sign, $\kappa L\simeq3.747$. In the shaded window ($3.747\lesssim\kappa L\lesssim5.699$), the fourth cumulants of the time-integrated and of the instantaneous charge [Eq.~\eqref{eq_static}] have opposite signs.}
    \label{fig2}
\end{figure}

\textit{Variance.}---We now focus on the integrated electrode charge (i.e. the weights are given by $w_i=-z_ix/L$), for a symmetric electrolyte ($z_\pm=\pm z$, $D_\pm=D$, $N_\pm=n \mathcal{A}L$) at $V=0$, with $\kappa=(2\beta nz^2/\varepsilon)^{1/2}$ the inverse Debye length. The symmetry $\pm\to\mp$, $\lambda\to-\lambda$ implies that the charge density is odd in $\lambda$ and the mass density $\rho_m=q_++q_-$ even. At first order, Eqs.~\eqref{eq_EL1}-\eqref{eq_EL2} are linear and solved in closed form \cite{SM}, and we get
\begin{equation}
    K_2=\frac{\varepsilon}{\beta D\kappa^2L}\,F\!\left(\frac{\kappa L}{2}\right),
    \label{eq_K}
\end{equation}
with $F(y)=y\coth y\left(3y\coth y-3-y\tanh y\right)$. For thin cells ($\kappa L\ll1$), $K_2\simeq nz^2L^3/(30D)$ is the result for independent ions diffusing between two reflecting walls. For thick cells ($\kappa L\gg1$), $K_2\simeq2\kB T\,RC_{\rm dl}^2$ is the Johnson--Nyquist noise of an RC circuit, with the bulk resistance $R=L/(\varepsilon D\kappa^2)$ and the capacitance $C_{\rm dl}=\varepsilon\kappa/2$ of the two Debye layers in series [Fig.~\ref{fig2}(a)].

\textit{Fourth cumulant.}---At second order, the mass density is deformed, $\rho_m=2n+\lambda^2\rho_m^{(2)}$, and $\rho_m^{(2)}$ is obtained explicitly \cite{SM}. Thanks to the variational principle, the profiles at second order give $\alpha$ to fourth order, and we obtain
\begin{equation}
    K_4=\frac{nz^4L^7}{D^3}\,\frac{\mathcal{N}(\kappa L/2)}{(\kappa L/2)^8\sinh^7(\kappa L/2)},
    \label{eq_K4}
\end{equation}
where $\mathcal{N}$ is an explicit combination of powers and hyperbolic functions: with $y=\kappa L/2$, $S=\sinh y$ and $C=\cosh y$, $\mathcal{N}(y)=\frac{1}{98304}\big[S\sum_{k=0}^{3}a_k(y)S^{2k}-yC\sum_{k=0}^{3}b_k(y)S^{2k}\big]$, where $a_k$ and $b_k$ are even polynomials in $y$ of degree at most 4, with integer coefficients \cite{SM}. $K_4$ is negative in thin cells, where $K_4\to-\frac{59}{207900}nz^4L^7/D^3$, and positive in thick cells, where $K_4\simeq nz^4L^3/(2D^3\kappa^4)$. Strikingly, the fourth cumulant  changes sign at $\kappa L\simeq3.747$ [Fig.~\ref{fig2}(b)]. 

The sign of $K_4$ tells whether sustaining a larger charge becomes harder or easier, relative to expectations from small fluctuations about the mean. In thin cells, the ions are almost independent, and a larger charge requires pushing the same ions further towards the walls, which becomes impossible once all the cations are on one side and all the anions on the other: the charge is bounded, and the distribution has light tails. In thick cells, the charge is stored in the Debye layers, backed by an electroneutral bulk that acts as a reservoir: on the optimal path, counter-ions are recruited from the bulk into the layers [Fig.~\ref{fig_prof}(b)], which increases the capacitance of the layers, and the tails are heavier than Gaussian. This recruitment depletes the salt in the bulk, a mechanism known from the charging of electrolytic cells at large voltages, where it remains negligible as long as the layers hold a small fraction of the ions~\cite{Bazant2004,Palaia2025,Palaia2025a,Janssen2018}: here, the depletion appears at order $\lambda^2$ and controls the sign of $K_4$. The role of the salt is made explicit by freezing the mass density  ($\rho_m^{(2)}=0$): $K_4$ is then found to be negative for all $\kappa L$ \cite{SM}. Since $\alpha$ is a maximum over the profiles, the relaxation of the salt can only increase $K_4$, and the change of sign occurs when the bulk becomes a large enough reservoir.

\textit{Brownian dynamics.}---To test these predictions, we perform Brownian dynamics simulations of the one-dimensional description itself, in which each ion is described by its position $x$ only, its charge being spread uniformly over the transverse area $\Acal$. The densities of this model obey Eq.~\eqref{eq_spnp} exactly~\cite{Dean1996}: the only approximation of the theory is then the weak-noise limit $N=nL\Acal\to\infty$ \cite{SM}.
The variance of $Q_\tau$ agrees with Eq.~\eqref{eq_K} within error bars for $0.3\leq\kappa L\leq30$ [Fig.~\ref{fig2}(a)].
For $\kappa L\leq1$, the normalized fourth cumulant $K_4/K_2^2$ agrees with Eq.~\eqref{eq_K4} within $5\%$, and the change of sign is confirmed [Fig.~\ref{fig2}(b)]. For larger $\kappa L$, finite-$N$ corrections are controlled by $(\kappa L)^2/(4N)$, and we extrapolate to $N\to\infty$ for $\kappa L=10$~\cite{SM}.

\textit{Optimal profiles are not equilibrium profiles at a voltage.}---For a given tilt $\lambda$ and at zero voltage, the profiles that maximize Eq.~\eqref{eq_var} separate cations and anions on opposite sides of the capacitor, and therefore look like the profiles that would be obtained at equilibrium with a nonzero voltage. One may therefore ask whether the optimal profiles obtained at $V=0$ and $\lambda\neq0$ coincide with equilibrium profiles at some voltage, through a mapping $V(\lambda)$. At linear order, the equilibrium charge density at voltage $V$ is $\propto\sinh\kappa x$ \cite{Bazant2004} and the field is screened, whereas the optimal profile also contains a term $\propto x\cosh\kappa x$, and a field persists in the bulk \cite{SM}. Therefore, a voltage can be chosen to reproduce the mean charge, but not the profile, nor the cost to maintain it. As a confirmation, at second order, the excess of salt at equilibrium is a local function of the charge density, $\rho_c^2/(4z^2n)$, confined to the Debye layers, whereas the optimal mass density contains an additional nonlocal term that depletes the bulk [Fig.~\ref{fig_prof}(b)]: the tilt pushes cations and anions in the same direction, which no electric potential can do~\cite{SM}.

A similar question arises regarding the change of sign of the fourth cumulant, as we may ask whether it can emerge within a simpler equilibrium view of the problem. At equilibrium, the instantaneous charge $Q$ couples linearly to the voltage: imposing $\pm V$ multiplies the equilibrium distribution by $\ex{2\beta VQ}$. Its cumulants are therefore derivatives of the charge--voltage curve, and, with $C(\Delta\Psi)$ the ionic differential capacitance at voltage $\Delta\Psi=2V$~\cite{Kornyshev2007}, exactly
\begin{equation}
    \frac{\langle Q^2\rangle_c}{\Acal}=\kB T\,C(0),\qquad\frac{\langle Q^4\rangle_c}{\Acal}=(\kB T)^3\,C''(0).
    \label{eq_static}
\end{equation}
The sign of the fourth cumulant is that of the curvature of the capacitance: negative in thin cells, where the charge saturates, and positive in thick cells, where the Gouy--Chapman capacitance increases with the voltage. Solving the Poisson--Boltzmann equation to third order in $V$, we find that it changes sign when $u\cosh(\kappa L)-4u+3=6(u-1)^2$, with $u=\sinh(\kappa L)/\kappa L$, i.e. at $\kappa L\simeq5.699$ \cite{SM}.

The two crossovers differ. For $3.75\lesssim\kappa L\lesssim5.70$, the instantaneous charge has light tails while the time-averaged charge has heavy tails: an atypical charge is suppressed in a snapshot, but favored when it must be sustained over time. The variational principle identifies the origin of this difference. Restricting the maximization in Eq.~\eqref{eq_var} to equilibrium profiles at voltage $V$, whose cost $\beta V^2/R$ involves a resistance independent of $V$ (the numbers of ions are fixed), describes an RC circuit with the nonlinear capacitance of the cell: its fourth cumulant has exactly the sign of the static one, and changes sign at $\kappa L\simeq5.70$ \cite{SM}. The shift to $\kappa L\simeq3.75$ is entirely due to the fact that the optimal profiles are not equilibrium profiles: the tilt acts differently on the salt and on the charge, and recruits counter-ions into the layers more efficiently than any voltage.

\begin{figure}[t]
    \centering
    \includegraphics[width=\columnwidth]{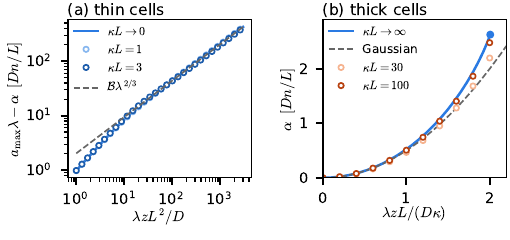}
    \caption{Full large deviations. (a) Thin cells: subleading term $a_{\max}\lambda-\alpha$ as a function of $\lambda zL^2/D$, for independent ions (solid line), numerical solution of the full equations for $\kappa L=1$ and 3 (symbols), and $\mathcal{B}\lambda^{2/3}$ (dashed). (b) Thick cells: $\alpha$ as a function of $\lambda zL/(D\kappa)$, for $\kappa L\to\infty$ [Eq.~\eqref{eq_thick}, solid line, ending at the maximal tilt], numerics for $\kappa L=30$ and 100 (symbols), and Gaussian approximation (dashed).}
    \label{fig3}
\end{figure}

\textit{Full large deviations.}---Beyond cumulants, $\alpha(\lambda)$ is obtained exactly in two limits (Fig.~\ref{fig3}). For $\kappa L\ll1$, the ions are independent: the electrostatic terms drop out, and the change of variables $u_+=g'/g$ turns Eq.~\eqref{eq_EL2} for the cations into $-Dg''+(\lambda zx/L)g=c_+g$, with $g'(\pm L/2)=0$. This equation is solved by Airy functions \cite{Abramowitz1972}: it is the tilted generator of the time-integrated position of a Brownian particle between reflecting walls, a classical example of Brownian functional~\cite{Majumdar2005,Majumdar2005a}. The SCGF is $\alpha=-2nL\,c_+(\lambda)$, with $c_+$ the lowest eigenvalue, and $\alpha\simeq a_{\max}\lambda-\mathcal{B}\lambda^{2/3}$ at large $\lambda$, with $a_{\max}=znL$ the maximal charge per unit area, $\mathcal{B}$ being a constant that depends on the zeros of the Airy functions \cite{SM}. This limit agrees with the numerical solution of Eqs.~\eqref{eq_EL1}-\eqref{eq_EL2} for $\kappa L=1$ and 3 [Fig.~\ref{fig3}(a)].

For $\kappa L\gg1$, the optimal profile consists of two electrical double layers and of an electroneutral bulk, whose density is deformed, and Eq.~\eqref{eq_var} reduces to 

\begin{equation}
    \alpha=\max_{a,m}\left\{\lambda a-\frac{D}{2}\int\dd x\,\frac{m'^2}{m}-\frac{2D\Delta\psi^2}{\int\dd x/m}\right\},
    \label{eq_thick}
\end{equation}
where $a$ is the time-averaged charge per unit area, $m(x)$ the salt density of the bulk (density of each species, with $\int\dd x\,m=nL$), and $\Delta\psi=2\,\mathrm{arcsinh}[\kappa a/(4z\sqrt{n\,m_e})]$ the reduced potential drop $\beta z\Delta\phi$ across a layer, where $m_e=m(\pm L/2)$ is the salt density of the bulk at the outer edge of the layers. The optimal salt density is explicit, $m(x)=n[p+r\cos(2kx)]$, where the three parameters $p$, $r$ and $k$ are fixed, for a given charge $a$, by the normalization of $m$, by the potential drop $\Delta\psi$ and by the free edge density $m_e$; this gives $\alpha$ in parametric form~\cite{SM}. Stationary solutions exist only up to a maximal tilt $\lambda^*\simeq2.0\,D\kappa/(zL)$, a consequence of the exponential growth of the capacitance of the layers for point-like ions, which should be regularized by their finite size~\cite{Kilic2007}. This limit agrees with the numerical solution of Eqs.~\eqref{eq_EL1}-\eqref{eq_EL2} for $\kappa L=30$ and 100 [Fig.~\ref{fig3}(b)].

\textit{Discussion.}---  Our results provide three messages. First, the fourth cumulant probes the nonlinear response of the double layers from equilibrium fluctuations, without applying a large voltage. Unlike the impedance, which is a linear response, and unlike the differential capacitance, which is a static property, it combines the nonlinearity of the layers with the transport of ions, through the relaxation of the salt. Second, it is the first quantity sensitive to the nonlinear terms (multiplicative noise and coupling between charge and salt) of the stochastic PNP equations, since the linearized (Debye--H\"uckel) theory gives the variance exactly but a vanishing $K_4$. Third, comparing snapshots and time averages of the charge, which are both available in constant-potential simulations~\cite{Limmer2013,Scalfi2020,Desmarchelier2026}, isolates the dynamical mechanism of rare fluctuations. Natural extensions include the finite size of the ions and correlations beyond mean field, which strongly reduce the capacitance at high concentration~\cite{Desmarchelier2026}, nonzero voltages, and the other density observables covered by Eq.~\eqref{eq_var}.

\emph{Acknowledgments.---}
Part of this work was carried out with the assistance of Claude Opus 5.5 (model identifier \texttt{claude-opus-5-5}), an AI model developed by Anthropic, which contributed to analytical calculations, code writing, and plot design. All the results were checked by the authors, who take full responsibility for the content of this work.

\bibliography{refs}

\end{document}


\title{Exact non-Gaussian charge fluctuations of confined electrolytes\\ {\it Supplemental Material}}

\author{Pierre Illien}
\email{pierre.illien@sorbonne-universite.fr}
\affiliation{Sorbonne Universit\'e, CNRS, Physicochimie des \'Electrolytes et Nanosyst\`emes Interfaciaux (PHENIX), 4 place Jussieu, 75005 Paris, France}
\author{David T. Limmer}
\affiliation{Department of Chemistry, University of California, Berkeley, California 94720, USA}
\affiliation{Kavli Energy NanoScience Institute, Berkeley, California 94720, USA}
\affiliation{Materials Sciences Division, Lawrence Berkeley National Laboratory, Berkeley, California 94720, USA}
\author{Benjamin Rotenberg}
\affiliation{Sorbonne Universit\'e, CNRS, Physicochimie des \'Electrolytes et Nanosyst\`emes Interfaciaux (PHENIX), 4 place Jussieu, 75005 Paris, France}
\affiliation{R\'eseau sur le Stockage \'Electrochimique de l'\'Energie (RS2E), FR CNRS 3459, 80039 Amiens Cedex, France}

\date{\today}

\maketitle

\onecolumngrid
\setcounter{equation}{0}
\setcounter{figure}{0}
\setcounter{table}{0}
\setcounter{section}{0}
\renewcommand{\theequation}{S\arabic{equation}}
\renewcommand{\thefigure}{S\arabic{figure}}
\renewcommand{\thetable}{S\arabic{table}}
\renewcommand{\bibnumfmt}[1]{[S#1]}
\renewcommand{\citenumfont}[1]{S#1}
\renewcommand{\thesection}{S\arabic{section}}
\renewcommand{\thesubsection}{\thesection.\arabic{subsection}}
\makeatletter\renewcommand{\p@subsection}{}\makeatother
\setcounter{secnumdepth}{3}

\tableofcontents

\section{Path integral and saddle point for an arbitrary observable}
\label{SM_msr}

\subsection{Reminder on notations}

We consider $N_i$ ions of species $i$, with charges $z_i$ and diffusion coefficients $D_i$, between two parallel electrodes located at $x=\pm L/2$, of area $\Acal$, whose potentials are imposed to $\pm V$. The system is invariant in the transverse directions, and $\rho_i(x,t)$ denotes the density per unit volume, averaged over the transverse directions. The stochastic Poisson--Nernst--Planck (or Dean--Kawasaki) equations read
\begin{equation}
    \partial_t\rho_i=-\partial_xj_i,\qquad j_i=-D_i\partial_x\rho_i-\beta D_iz_i\rho_i\partial_x\varphi+\xi_i,\qquad \langle\xi_i(x,t)\xi_j(x',t')\rangle=\frac{2D_i\rho_i}{\Acal}\,\delta_{ij}\delta(x-x')\delta(t-t'),
    \label{eqS_spnp}
\end{equation}
to be understood in the It\^o sense, with $-\varepsilon\partial_x^2\varphi=\sum_iz_i\rho_i$, $\varphi(\pm L/2,t)=\pm V$, and $j_i(\pm L/2,t)=0$ (impermeable electrodes). The solution of Poisson's equation is $\varphi=2Vx/L+\mathcal{G}\ast\sum_iz_i\rho_i$, with the Dirichlet Green function $\mathcal{G}(x,y)=(L/2-x_>)(x_<+L/2)/(\varepsilon L)$, $x_>=\max(x,y)$, $x_<=\min(x,y)$.

We consider a time-additive observable $\Ocal_\tau=\int_0^\tau\dd t\,\Ocal[\rho_+(\cdot,t),\rho_-(\cdot,t)]$, where $\Ocal$ is an arbitrary functional of the instantaneous profiles, proportional to $\Acal$. We write $\Ocal=\Acal\,\Omega[\rho]$.

\subsection{Path integral formulation}

We follow the Martin--Siggia--Rose--Janssen--De Dominicis approach~\cite{Martin1973,Janssen1976,DeDominicis1978b} to reformulate the stochastic dynamics described by Eq. \eqref{eqS_spnp} as a path integral. Since the noises $\xi_i$ are Gaussian, with the variance given in Eq.~\eqref{eqS_spnp}, the probability of a realization of the noises is proportional to $\exp\left(-\Acal\int\dd t\int\dd x\;\xi_i^2/(4D_i\rho_i)\right)$. The probability of a realization of the densities is obtained by summing over all the realizations of the noises that satisfy the continuity equations:
\begin{equation}
    P[\rho_+,\rho_-]\sim\int\prod_{i=\pm}\mathcal{D}\xi_i\;\delta\left(\partial_t\rho_i+\partial_xj_i\right)\exp\left(-\Acal\int_0^\tau\dd t\int_{-L/2}^{L/2}\dd x\;\frac{\xi_i^2}{4D_i\rho_i}\right).
\end{equation}
Since Eq.~\eqref{eqS_spnp} is understood in the It\^o sense, the Jacobians associated with the changes of variables performed below are constant, and they are absorbed in the normalization. The $\delta$-functionals are then written with auxiliary (response) fields $\hat\rho_i$:
\begin{equation}
    \delta\left(\partial_t\rho_i+\partial_xj_i\right)\sim\int\mathcal{D}\hat\rho_i\;\exp\left[-\int_0^\tau\dd t\int_{-L/2}^{L/2}\dd x\;\hat\rho_i\left(\partial_t\rho_i+\partial_xj_i\right)\right].
\end{equation}
Note that there is no need to make the argument of the exponential pure imaginary, since the form of the contour of integration on $\hat\rho_i$ is irrelevant in what follows \cite{Zinn-Justin2002}.

Integrating by parts the second term in the integrand yields $-\int\dd x\,\hat\rho_i\,\partial_xj_i=\int\dd x\,\hat\rho_i'\,j_i-[\hat\rho_i\,j_i]_{-L/2}^{L/2}$, and the boundary term vanishes because of the no-flux conditions $j_i(\pm L/2,t)=0$. Inserting the expression of the current, $j_i=-D_i(\rho_i'+\beta z_i\rho_i\varphi')+\xi_i$, the exponent becomes
\begin{equation}
    -\int\dd t\int\dd x\left[\hat\rho_i\partial_t\rho_i+D_i\hat\rho_i'\left(\rho_i'+\beta z_i\rho_i\varphi'\right)\right]+\int\dd t\int\dd x\;\hat\rho_i'\,\xi_i-\Acal\int\dd t\int\dd x\;\frac{\xi_i^2}{4D_i\rho_i},
\end{equation}
where primes denote derivatives with respect to $x$. The noises then appear linearly and quadratically in the exponent, and the Gaussian integral over $\xi_i$ gives
\begin{equation}
    \int\mathcal{D}\xi_i\;\exp\left(-\Acal\int\dd t\int\dd x\,\frac{\xi_i^2}{4D_i\rho_i}+\int\dd t\int\dd x\;\hat\rho_i'\,\xi_i\right)\propto\exp\left(\int\dd t\int\dd x\;\frac{D_i\rho_i\hat\rho_i'^2}{\Acal}\right),
\end{equation}
the prefactor cancelling with the normalization of the noise measure. We perform the change of variables $\hat\rho_i\to\Acal\hat\rho_i$ (whose Jacobian is a constant, absorbed in the normalization), so that the whole exponent is proportional to $\Acal$:
\begin{equation}
    P[\rho_+,\rho_-]\sim\int\mathcal{D}\hat\rho\;\exp\left(-\Acal\int_0^\tau\dd t\int_{-L/2}^{L/2}\dd x\;S[\rho,\hat\rho]\right),
    \qquad
    S=\sum_{i=\pm}\left[\hat\rho_i\partial_t\rho_i+D_i\hat\rho_i'\rho_i'+\beta D_iz_i\rho_i\hat\rho_i'\varphi'-D_i\rho_i\hat\rho_i'^2\right].
\end{equation}

Finally, the generating function of the observable $\Ocal_\tau$ is rewritten as $\langle\ex{\lambda\Ocal_\tau}\rangle=\int\mathcal{D}\rho\;\ex{\lambda\Ocal_\tau[\rho]}\,P[\rho]$. Since $\Ocal_\tau=\Acal\int_0^\tau\dd t\,\Omega[\rho(\cdot,t)]$ is also proportional to the area, the tilt can be included in the exponent, and

\begin{equation}
    \left\langle\ex{\lambda\Ocal_\tau}\right\rangle=\int\mathcal{D}\rho\,\mathcal{D}\hat\rho\;\ex{-\Acal\,\mathcal{S}_\tau},
    \qquad
    \mathcal{S}_\tau=\int_0^\tau\dd t\int_{-L/2}^{L/2}\dd x\sum_i\left[\hat\rho_i\partial_t\rho_i+D_i\hat\rho_i'\rho_i'+\beta D_iz_i\rho_i\hat\rho_i'\varphi'-D_i\rho_i\hat\rho_i'^2\right]-\lambda\int_0^\tau\dd t\;\Omega[\rho(\cdot,t)],
    \label{eqS_action}
\end{equation}
up to a contribution of the initial distribution. This is Eq.~\eqref{L-eq_action} of the main text. The distribution of the initial densities, $P_0[\rho(\cdot,0)]$, adds a term $-\Acal^{-1}\ln P_0$ to $\mathcal{S}_\tau$. For an equilibrium initial state, $P_0\propto\ex{-\beta\Acal\mathcal{F}[\rho]}$, where $\mathcal{F}$ is the free energy per unit area, so that this term is also proportional to $\Acal$; it is discussed in Sec.~\ref{SM_msr_var}.

\subsection{Variational treatment of the action}
\label{SM_msr_var}

For $\Acal\to\infty$ (weak noise), the integral is dominated by the saddle point $(q_i,p_i)$ of $\mathcal{S}_\tau$. To find it, we expand the generalized action around the path $(q_i,p_i)$: $\rho_i=q_i+\delta\rho_i$ and $\hat\rho_i=p_i+\delta\hat\rho_i$. Since the potential depends on the densities, it must also be expanded, $\varphi=\phi+\delta\varphi$, with $\phi=2Vx/L+\mathcal{G}\ast\sum_iz_iq_i$ the potential created by the optimal densities and $\delta\varphi=\mathcal{G}\ast\sum_iz_i\delta\rho_i$. The variation of the observable is $\delta\int\dd t\,\Omega=\sum_i\int\dd t\int\dd x\;w_i\,\delta\rho_i$, with
\begin{equation}
    w_i(x,t)\equiv\left.\frac{\delta\Omega}{\delta\rho_i(x)}\right|_{q(\cdot,t)}.
\end{equation}
At linear order in the perturbations,
\begin{align}
    \delta\mathcal{S}_\tau=\sum_{i=\pm}\int_0^\tau\dd t\int_{-L/2}^{L/2}\dd x\;\Big\{&-\lambda w_i\delta\rho_i+p_i\partial_t\delta\rho_i+(\partial_tq_i)\delta\hat\rho_i+D_i\left(p_i'\delta\rho_i'+q_i'\delta\hat\rho_i'\right)\nonumber\\
    &+\beta D_iz_i\left(q_ip_i'\delta\varphi'+p_i'\phi'\delta\rho_i+q_i\phi'\delta\hat\rho_i'\right)-D_i\left(p_i'^2\delta\rho_i+2q_ip_i'\delta\hat\rho_i'\right)\Big\}.
\end{align}
The terms involving derivatives of the perturbations are integrated by parts:
\begin{align}
    \int\dd x\;D_ip_i'\delta\rho_i'&=\Big[D_ip_i'\delta\rho_i\Big]_{-L/2}^{L/2}-\int\dd x\;D_ip_i''\delta\rho_i,\\
    \int\dd x\;\beta D_iz_iq_ip_i'\delta\varphi'&=\Big[\beta D_iz_iq_ip_i'\delta\varphi\Big]_{-L/2}^{L/2}-\int\dd x\;\beta D_iz_i(q_ip_i')'\delta\varphi,\\
    -\int\dd x\;\left(J_i+2D_iq_ip_i'\right)\delta\hat\rho_i'&=-\Big[\left(J_i+2D_iq_ip_i'\right)\delta\hat\rho_i\Big]_{-L/2}^{L/2}+\int\dd x\;\left(J_i+2D_iq_ip_i'\right)'\delta\hat\rho_i,\\
    \int\dd t\;p_i\partial_t\delta\rho_i&=\Big[p_i\delta\rho_i\Big]_0^\tau-\int\dd t\;(\partial_tp_i)\delta\rho_i,
\end{align}
where $J_i\equiv-D_i(q_i'+\beta z_iq_i\phi')$ is the deterministic (Nernst--Planck) flux on the optimal path, as in the main text [Eq.~\eqref{L-eq_saddle_q}]. The variation is the sum of a bulk term, a spatial boundary term and a temporal boundary term, which must vanish separately:

\begin{itemize}

\item \textbf{Bulk term.} The term in $\delta\varphi$ is rewritten using $\delta\varphi=\mathcal{G}\ast\sum_jz_j\delta\rho_j$ and the symmetry $\mathcal{G}(x,y)=\mathcal{G}(y,x)$ (exchanging the integration variables and the species indices):
\begin{equation}
    -\sum_i\int\dd x\;\beta D_iz_i(q_ip_i')'\,\delta\varphi=-\sum_i\int\dd x\;\beta z_i\,\chi\,\delta\rho_i,
    \qquad
    \chi\equiv\sum_jD_jz_j\,\mathcal{G}\ast(q_jp_j')'.
\end{equation}
The bulk term then reads
\begin{align}
    \delta\mathcal{S}_\tau^{\rm bulk}=\sum_i\int\dd t\int\dd x\;\Big\{&\Big[-\lambda w_i+\beta D_iz_ip_i'\phi'-D_ip_i'^2-D_ip_i''-\partial_tp_i-\beta z_i\chi\Big]\delta\rho_i\nonumber\\
    &+\Big[\partial_tq_i+2D_i(q_ip_i')'-D_iq_i''-\beta D_iz_i(q_i\phi')'\Big]\delta\hat\rho_i\Big\}.
\end{align}
It vanishes for all $\delta\rho_i$ and $\delta\hat\rho_i$ if the two brackets vanish, i.e.

\begin{align}
    \partial_tq_i&=D_iq_i''-2D_i(q_ip_i')'+\beta D_iz_i(q_i\phi')',\label{eqS_q}\\
    \partial_tp_i&=-D_ip_i''-D_ip_i'^2+\beta D_iz_ip_i'\phi'-\beta z_i\chi-\lambda w_i,\label{eqS_p}
\end{align}
where $\chi$ comes from the dependence of the potential on the densities, and is the solution of
\begin{equation}
    -\varepsilon\chi''=\sum_jD_jz_j(q_jp_j')',\qquad\chi(\pm L/2,t)=0.
    \label{eqS_chi}
\end{equation}
The boundary condition on $\chi$ comes from the one on $\delta\varphi$: since the potential is imposed at the electrodes, a fluctuation of the densities does not change it at the walls, $\delta\varphi(\pm L/2,t)=0$. This is why $\delta\varphi=\mathcal{G}\ast\sum_jz_j\delta\rho_j$ involves the Dirichlet Green function, which satisfies $-\varepsilon\partial_x^2\mathcal{G}(x,y)=\delta(x-y)$ and $\mathcal{G}(\pm L/2,y)=0$. The field $\chi=\mathcal{G}\ast f$, with $f=\sum_jD_jz_j(q_jp_j')'$, inherits these two properties: $-\varepsilon\chi''=f$ and $\chi(\pm L/2,t)=0$.
The observable only enters through $w_i$; note that for a generic nonlinear functional, $w_i$ depends on $q$. Eqs.~\eqref{eqS_q}-\eqref{eqS_p} are Eqs.~\eqref{L-eq_saddle_q}-\eqref{L-eq_saddle_p} of the main text.

\item \textbf{Spatial boundary term.}
\begin{equation}
    \delta\mathcal{S}_\tau^{{\rm BC},x}=\sum_i\int\dd t\;\Big[D_ip_i'\delta\rho_i+\beta D_iz_iq_ip_i'\delta\varphi-\left(J_i+2D_iq_ip_i'\right)\delta\hat\rho_i\Big]_{-L/2}^{L/2}.
\end{equation}
Since the potential is imposed at the electrodes, $\delta\varphi(\pm L/2,t)=0$. The densities at the walls are not imposed, so that $\delta\rho_i(\pm L/2,t)$ is arbitrary, which gives $p_i'(\pm L/2,t)=0$. Similarly, $\delta\hat\rho_i(\pm L/2,t)$ is arbitrary, which gives $J_i+2D_iq_ip_i'=0$ at the walls. On the optimal path, the total flux of species $i$ is $J_i+2D_iq_ip_i'$ [Eq.~\eqref{eqS_q} reads $\partial_tq_i=-(J_i+2D_iq_ip_i')'$], i.e. the sum of the deterministic Nernst--Planck flux and of the noise-induced flux $2D_iq_ip_i'$: the no-flux condition is recovered as a natural boundary condition of the variational problem. Combined with $p_i'(\pm L/2,t)=0$, it gives $J_i(\pm L/2,t)=0$.

\item \textbf{Temporal boundary term.}
\begin{equation}
    \delta\mathcal{S}_\tau^{{\rm BC},t}=\sum_i\int\dd x\;\Big[p_i(x,\tau)\,\delta\rho_i(x,\tau)-p_i(x,0)\,\delta\rho_i(x,0)\Big].
\end{equation}
The final densities are free, so that $\delta\rho_i(x,\tau)$ is arbitrary and $p_i(x,\tau)=0$. At $t=0$, the condition depends on the preparation of the initial state. For a quenched initial condition, $\rho_i(x,0)=\rho_{0,i}(x)$ is fixed, $\delta\rho_i(x,0)=0$, and the condition is $q_i(x,0)=\rho_{0,i}(x)$, with $p_i(x,0)$ free. For an annealed (equilibrium) initial condition, the weight $\ex{-\beta\Acal\mathcal{F}[\rho(\cdot,0)]}$ adds $\beta\mathcal{F}$ to $\mathcal{S}_\tau$, with, at the mean-field level,
\begin{equation}
    \beta\mathcal{F}[\rho]=\sum_i\int\dd x\;\rho_i\left(\ln\rho_i-1\right)+\frac{\beta}{2}\int\dd x\;\rho_c\,(\mathcal{G}\ast\rho_c)+\beta\int\dd x\;\rho_c\,\frac{2Vx}{L},\qquad\rho_c=\sum_iz_i\rho_i.
\end{equation}
Its variation, $\int\dd x\,\beta\frac{\delta\mathcal{F}}{\delta\rho_i}\delta\rho_i(x,0)$, combines with the term $-\int\dd x\,p_i(x,0)\delta\rho_i(x,0)$, and $\delta\rho_i(x,0)$ is now arbitrary, up to the conservation of the number of ions, which allows for an additive constant. Hence $p_i(x,0)=\beta\,\delta\mathcal{F}/\delta\rho_i(x)+\mathrm{const}=\ln q_i(x,0)+\beta z_i\phi(x,0)+\mathrm{const}$.

The initial condition only affects the cumulant generating function at order $\tau^0$, and we will not need to specify it in what follows, which will focus on the stationary limit of the problem.

\end{itemize}

Eq.~\eqref{eqS_q} (resp. \eqref{eqS_p}) is first order in time, to be integrated forward (resp. backward), and second order in space: each requires one temporal and two spatial conditions, which are provided by the boundary terms above. We summarize the main equations to be considered, together with their spatial and temporal boundary conditions:
\begin{align}
    &\partial_tq_i=-\left(J_i+2D_iq_ip_i'\right)',\qquad J_i=-D_i\left(q_i'+\beta z_iq_i\phi'\right),\nonumber\\
    &\partial_tp_i=-D_ip_i''-D_ip_i'^2+\beta D_iz_ip_i'\phi'-\beta z_i\chi-\lambda w_i,\nonumber\\
    &-\varepsilon\phi''=\sum_jz_jq_j,\qquad -\varepsilon\chi''=\sum_jD_jz_j(q_jp_j')',\nonumber
\end{align}
with the spatial boundary conditions
\begin{equation}
    p_i'(\pm L/2,t)=0,\qquad J_i(\pm L/2,t)=0,\qquad \phi(\pm L/2,t)=\pm V,\qquad \chi(\pm L/2,t)=0,\nonumber
\end{equation}
the final condition $p_i(x,\tau)=0$, and the initial condition $q_i(x,0)=\rho_{0,i}(x)$ (quenched) or $p_i(x,0)=\ln q_i(x,0)+\beta z_i\phi(x,0)+\mathrm{const}$ (annealed).

Finally, we show that, on the saddle point, the SCGF takes a simple form. We recall $\ln\langle\ex{\lambda\Ocal_\tau}\rangle\simeq-\Acal\,\mathcal{S}_\tau[q,p]$, with
\begin{equation}
    -\mathcal{S}_\tau[q,p]=\lambda\int_0^\tau\dd t\;\Omega[q]-\sum_i\int_0^\tau\dd t\int\dd x\left\{p_i\partial_tq_i+D_ip_i'q_i'+\beta D_iz_iq_ip_i'\phi'-D_iq_ip_i'^2\right\}.
\end{equation}
This expression simplifies. Multiplying Eq.~\eqref{eqS_q} by $p_i$ and integrating by parts,
\begin{equation}
    \int\dd x\;p_i\partial_tq_i=-\Big[p_i\left(J_i+2D_iq_ip_i'\right)\Big]_{-L/2}^{L/2}-\int\dd x\left\{D_ip_i'q_i'+\beta D_iz_iq_ip_i'\phi'-2D_iq_ip_i'^2\right\}.
\end{equation}
The boundary term vanishes since the total flux vanishes at the walls. The first three terms in the braces of the previous equation therefore sum to $\int\dd x\,2D_iq_ip_i'^2$, the braces reduce to $D_iq_ip_i'^2$, and
\begin{equation}
    \ln\left\langle\ex{\lambda\Ocal_\tau}\right\rangle\simeq\Acal\left\{\lambda\int_0^\tau\dd t\;\Omega[q(\cdot,t)]-\sum_i\int_0^\tau\dd t\int\dd x\;D_iq_ip_i'^2\right\}.
    \label{eqS_psi}
\end{equation}
The cumulants of $\Ocal_\tau$ are proportional to $\Acal$. When they also grow linearly with $\tau$, which is the case for time-additive observables, the scaled cumulant generating function (SCGF) per unit area is $\alpha(\lambda)=\lim_{\Acal,\tau\to\infty}\ln\langle\ex{\lambda\Ocal_\tau}\rangle/(\Acal\tau)$.

\section{Stationary limit}
\label{SM_stat}

\subsection{Euler-Lagrange equations}

\textbf{Stationary paths.} For $\tau\to\infty$, we assume that the optimal path is stationary, $\partial_tq_i=0$. Eq.~\eqref{eqS_q} then states that the total flux $J_i+2D_iq_ip_i'$ is uniform; since it vanishes at the walls, it vanishes everywhere:
\begin{equation}
    p_i'=u_i\equiv-\frac{J_i}{2D_iq_i}=\frac{1}{2}\left(\frac{q_i'}{q_i}+\beta z_i\phi'\right).
    \label{eqS_u}
\end{equation}
The noise exactly compensates the deterministic relaxation of the profile. Hence $p_i=P_i(x)+g_i(t)$, and Eq.~\eqref{eqS_p}, whose right-hand side is then time-independent, gives $p_i=P_i(x)+c_it$, where the constants $c_i$ are fixed by the boundary conditions. With $u_i=P_i'$, the stationary equations are
\begin{align}
    q_i'&=q_i\left(2u_i-\beta z_i\phi'\right),\label{eqS_EL1}\\
    D_iu_i'&=-D_iu_i^2+\beta D_iz_iu_i\phi'-\beta z_i\chi-\lambda w_i(x)-c_i,\label{eqS_EL2}
\end{align}
with $\phi$ and $\chi$ given by 
\begin{eqnarray}
	-\varepsilon\phi''&=&\sum_jz_jq_j, \\
	-\varepsilon\chi''&=&\sum_jD_jz_j(q_ju_j)',
\end{eqnarray}
with the conditions
\begin{equation}
 \phi(\pm L/2)=\pm V,\qquad
 \chi(\pm L/2)=0,\qquad
 u_i(\pm L/2)=0,\qquad
 \int_{-L/2}^{L/2}\dd x\,q_i=N_i/\Acal.
    \label{eqS_bc}
\end{equation}
Eqs.~\eqref{eqS_EL1}-\eqref{eqS_EL2} are Eqs.~\eqref{L-eq_EL1}-\eqref{L-eq_EL2} of the main text. Eq.~\eqref{eqS_EL1} is first order, and its amplitude is fixed by the normalization; Eq.~\eqref{eqS_EL2} is first order with two boundary conditions, which fixes $c_i$. The $c_i$'s are the Lagrange multipliers associated with the conservation of the numbers of ions, a consequence of the impermeability of the walls. The uniform part of $p_i$ is irrelevant, since the action only depends on $\partial_t$ and spatial derivatives of $p_i$, and the numbers of ions are conserved. From Eq.~\eqref{eqS_psi}, the SCGF is
\begin{equation}
    \alpha(\lambda)=\lambda\,\Omega[q]-\gamma_0[q],\qquad\gamma_0[q]\equiv\sum_i\int\dd x\;D_iq_iu_i^2=\sum_i\int\dd x\;\frac{J_i^2}{4D_iq_i}.
    \label{eqS_alpha}
\end{equation}

\subsection{Variational principle}
\label{SM_var}

We show here that the stationary equations derive from a variational principle. For a profile $q$ satisfying the constraints $\int\dd x\,q_i=N_i/\Acal$, we define
\begin{equation}
    \Lambda[q]\equiv \lambda\,\Omega[q]-\gamma_0[q] =\lambda\,\Omega[q]- \sum_i\int\dd x\;D_iq_iu_i^2
\end{equation}
where $u_i$ is regarded as a functional of the densities through Eq.~\eqref{eqS_u}, $\phi$ being the potential created by $q$. 

We first compute the variation of $\gamma_0$. With $\delta u_j=\frac{1}{2}(\delta q_j/q_j)'+\frac{1}{2}\beta z_j\delta\phi'$,
\begin{equation}
    \delta\gamma_0=\sum_jD_j\int\dd x\left(u_j^2\delta q_j+2u_jq_j\delta u_j\right)=\sum_jD_j\int\dd x\left[u_j^2\delta q_j+u_jq_j\left(\frac{\delta q_j}{q_j}\right)'+\beta z_ju_jq_j\delta\phi'\right].
\end{equation}
The second term is integrated by parts (the boundary term vanishes since $u_j(\pm L/2)=0$), and, using $q_j'/q_j=2u_j-\beta z_j\phi'$ [Eq.~\eqref{eqS_EL1}],
\begin{equation}
    \int\dd x\;u_jq_j\left(\frac{\delta q_j}{q_j}\right)'=-\int\dd x\;\frac{(u_jq_j)'}{q_j}\,\delta q_j=-\int\dd x\left[u_j'+u_j\left(2u_j-\beta z_j\phi'\right)\right]\delta q_j.
\end{equation}
The third term is integrated by parts ($\delta\phi$ vanishes at the walls, where the potential is imposed), and, with $\delta\phi=\mathcal{G}\ast\sum_kz_k\delta q_k$ and the symmetry of $\mathcal{G}$,
\begin{equation}
    \sum_jD_j\beta z_j\int\dd x\;u_jq_j\,\delta\phi'=-\sum_k\beta z_k\int\dd x\;\chi\,\delta q_k,\qquad\chi=\mathcal{G}\ast\sum_jD_jz_j(q_ju_j)',
\end{equation}
i.e. the field $\chi$ of the stationary equations. Collecting the three terms,
\begin{equation}
    \frac{\delta\gamma_0}{\delta q_i}=-D_iu_i'-D_iu_i^2+\beta D_iz_iu_i\phi'-\beta z_i\chi.
\end{equation}
Since $\delta\Omega/\delta q_i=w_i$,
\begin{equation}
    \frac{\delta\Lambda}{\delta q_i}=\lambda w_i+D_iu_i'+D_iu_i^2-\beta D_iz_iu_i\phi'+\beta z_i\chi=-c_i,
\end{equation}
where the last equality is Eq.~\eqref{eqS_EL2}. The stationary equations are thus the Euler--Lagrange equations of $\Lambda$ under the constraints $\int\dd x\,q_i=N_i/\Acal$, the $c_i$'s being the Lagrange multipliers, and the SCGF can be rewritten as
\begin{equation}
    \alpha(\lambda)=\max_q\left\{\lambda\,\Omega[q]-\sum_i\int\dd x\,D_iq_iu_i^2\right\}=\max_q\left\{\lambda\,\Omega[q]-\sum_i\int\dd x\,\frac{J_i[q]^2}{4D_iq_i}\right\}.
    \label{eqS_var}
\end{equation}
This principle holds for any functional $\Omega$, provided the optimal path is stationary.

A few comments follow:

\begin{itemize}

\item \textbf{Link with the rate function.} The time average $a=\Ocal_\tau/(\Acal\tau)$ is a random variable, whose distribution takes the large-deviation form $P(a)\simeq\ex{-\Acal\tau I(a)}$. The rate function $I(a)\geq0$ vanishes only at the typical value of $a$: otherwise, it represents the cost of an atypical value of the observable. We then write the generating function as an integral over $a$,
\begin{equation}
    \left\langle\ex{\lambda\Ocal_\tau}\right\rangle=\int\dd a\;P(a)\,\ex{\lambda\Acal\tau a}\simeq\int\dd a\;\ex{\Acal\tau f(a)},\qquad \text{with~} f(a)=\lambda a-I(a).
\end{equation}
For $\Acal\tau\to\infty$, the integral is dominated by the maximum $a^*$ of $f$, and applying Laplace's method \cite{Bender1999} yields $\int\dd a\,\ex{\Acal\tau f(a)}\simeq\ex{\Acal\tau f(a^*)}\sqrt{2\pi/[\Acal\tau|f''(a^*)|]}$, so that $\ln\langle\ex{\lambda\Ocal_\tau}\rangle/(\Acal\tau)=f(a^*)+\mathcal{O}[\ln(\Acal\tau)/(\Acal\tau)]$, and
\begin{equation}
    \alpha(\lambda)=\max_a\left[\lambda a-I(a)\right].
\end{equation}
The SCGF and the rate function are related by a Legendre transform. The converse operation, $I(a)=\max_\lambda[\lambda a-\alpha(\lambda)]$, is the G\"artner--Ellis theorem~\cite{Gartner1977,Ellis1984}, which guarantees the existence of a large-deviation principle when $\alpha$ is differentiable. Since $\Lambda$ is stationary at $q^*$, the dependence of $q^*$ on $\lambda$ does not contribute to $\alpha'(\lambda)$ (envelope theorem): $\alpha'(\lambda)=\Omega[q^*]$, so that $I(a)=\gamma_0[q^*]=\min\{\gamma_0[q]:\Omega[q]=a,\int q_i=N_i/\Acal\}$, and $\lambda$ is the Lagrange multiplier associated with the constraint $\Omega[q]=a$. This is used in the numerical resolution of the equations (Sec.~\ref{SM_num}).

\item \textbf{Quadratic error.} $\Lambda$ is stationary at the optimal profile $q^*$, under the constraints $\int\dd x\,q_i=N_i/\Acal$. For an admissible perturbation $\delta q$, i.e. such that $\int\dd x\,\delta q_i=0$,
\begin{equation}
    \Lambda[q^*+\delta q]=\Lambda[q^*]+\sum_i\int\dd x\left.\frac{\delta\Lambda}{\delta q_i}\right|_{q^*}\delta q_i+\mathcal{O}(\delta q^2)=\Lambda[q^*]+\mathcal{O}(\delta q^2),
\end{equation}
since $\delta\Lambda/\delta q_i=-c_i$ is a constant and $\int\dd x\,\delta q_i=0$. Hence, if a trial profile is exact up to order $\lambda^k$, the error on $\Lambda$ is of order $\lambda^{2(k+1)}$, and $\Lambda$ gives $\alpha$ exactly up to order $\lambda^{2k+1}$. This result is used in subsequent sections to determine the second (resp. fourth) cumulant by solving the problem at order 1 (resp. 2) in $\lambda$.

\item \textbf{Linear observables.} For observables which are linear in the densities, i.e. which read $\Omega[\rho]=\sum_i\int\dd x\,w_i(x)\rho_i(x)$, the weights $w_i$ do not depend on the profiles, and act as fixed external potentials in Eq.~\eqref{eqS_EL2}. Examples are the electrode charge, $w_i=-z_ix/L$, the number of ions of species $i$ in a region $R$, $w_i=\mathbf{1}_R$, or the charge in a Debye layer, $w_i=z_i\mathbf{1}_R$.

\end{itemize}

\section{Particular case: integrated charge for a symmetric electrolyte}
\label{SM_charge}

In this Section, we specify our general formalism to the particular case where the observable of interest is the integrated charge at the electrode, and where the electrolyte is symmetric.

\subsection{The integrated charge at an electrode}

We denote by $\bar Q(t)$ the instantaneous charge carried by the positive electrode, located at $x=L/2$, and express it as a functional of the densities. Consider a cylinder of cross-section $s$, perpendicular to the electrode, with one face inside the electrolyte and the other one inside the conductor, where the electric field vanishes. The only contribution to the outward flux of the field comes from the face located in the electrolyte, whose outward normal is $-\boldsymbol{e}_x$. Since $\boldsymbol{E}=-\partial_x\varphi\,\boldsymbol{e}_x$, this flux is $s\,\partial_x\varphi(L/2,t)$, and Gauss' theorem gives $s\,\partial_x\varphi(L/2,t)=Q_{\rm in}/\varepsilon$, where $Q_{\rm in}$ is the charge carried by the area $s$ of the electrode. Since the system is invariant in the transverse directions,
\begin{equation}
    \bar Q(t)=\Acal\,\varepsilon\,\partial_x\varphi(L/2,t).
\end{equation}
To express $\partial_x\varphi(L/2,t)$ in terms of the densities, we multiply Poisson's equation, $-\varepsilon\partial_x^2\varphi=\sum_iz_i\rho_i$, by $x$ and integrate over $-L/2\leq x\leq L/2$. Integrating by parts,
\begin{equation}
    -\varepsilon\Big[x\,\partial_x\varphi\Big]_{-L/2}^{L/2}+\varepsilon\int_{-L/2}^{L/2}\dd x\;\partial_x\varphi=\int_{-L/2}^{L/2}\dd x\;x\sum_iz_i\rho_i.
\end{equation}
The first term is $-\varepsilon\frac{L}{2}\left[\partial_x\varphi(L/2,t)+\partial_x\varphi(-L/2,t)\right]$. Integrating Poisson's equation once over the cell and using global electroneutrality, $\int\dd x\sum_iz_i\rho_i=0$ (which holds at all times since the walls are impermeable), gives $\partial_x\varphi(L/2,t)=\partial_x\varphi(-L/2,t)$, so that the first term is $-\varepsilon L\,\partial_x\varphi(L/2,t)$. The second term is $\varepsilon[\varphi(L/2,t)-\varphi(-L/2,t)]=2\varepsilon V$. Hence
\begin{equation}
    \partial_x\varphi(L/2,t)=\frac{2V}{L}-\frac{1}{\varepsilon L}\int_{-L/2}^{L/2}\dd x\;x\sum_iz_i\rho_i(x,t),
    \qquad \text{and} \qquad
    \bar Q(t)=2C_0V-\frac{\Acal}{L}\int_{-L/2}^{L/2}\dd x\;x\sum_iz_i\rho_i(x,t),
\end{equation}
with $C_0=\varepsilon\Acal/L$ the capacitance of the ion-free capacitor. The first term is the charge of the bare capacitor, which does not fluctuate; the second one is the contribution of the ions.
 Subtracting the contribution of the bare capacitor, we define the ionic charge $Q(t)=\bar Q(t)-2C_0V$:
\begin{equation}
    Q[\rho]=-\frac{\Acal}{L}\int_{-L/2}^{L/2}\dd x\;x\sum_iz_i\rho_i.
    \label{eqS_Q}
\end{equation}
The time-integrated charge,
\begin{equation}
    Q_\tau=\int_0^\tau\dd t\;Q(t)=-\frac{\Acal}{L}\int_0^\tau\dd t\int_{-L/2}^{L/2}\dd x\;x\sum_iz_i\rho_i(x,t),
    \label{eqS_Qtau}
\end{equation}
is a time-additive observable of the form considered above, $Q_\tau=\Acal\int_0^\tau\dd t\,\Omega[\rho(\cdot,t)]$, with the linear functional $\Omega[\rho]=-\frac{1}{L}\int\dd x\,x\sum_iz_i\rho_i$, whose functional derivative is $\delta\Omega/\delta\rho_i(x)=-z_ix/L$. $Q_\tau$ involves the densities in the whole cell and at all times, and not only their values at the boundaries: the conjugate parameter $\lambda$ therefore appears in the bulk equations of the saddle-point problem [Eq.~\eqref{eqS_p}], and not in its boundary conditions.

For a symmetric electrolyte at $V=0$, the symmetry $x\to-x$, $\rho_\pm\to\rho_\mp$ implies $\langle Q_\tau\rangle=0$. For $V\neq0$, $\langle Q_\tau\rangle=\tau\,Q_{\rm ions}(V)$, where $Q_{\rm ions}(V)$ is the equilibrium ionic charge, which is nonzero because of the Debye layers. This only adds a term linear in $\lambda$ to the cumulant generating function.

\subsection{Symmetric electrolyte}

In the following, we will consider a symmetric electrolyte, with $z_\pm=\pm z$, $D_\pm=D$, $N_\pm=n\Acal L$, and $\kappa^2=2\beta z^2n/\varepsilon$ ($\kappa$ being the inverse Debye length). We will only solve the case $V=0$. The equations are invariant under the exchange of the species combined with $\lambda\to-\lambda$. Hence the charge density $\rho_c=z(q_+-q_-)$, $\phi$, $\chi$, $u_+-u_-$ and $c_+-c_-$ are odd in $\lambda$, while the mass density $\rho_m=q_++q_-$, $u_++u_-$ and $c_++c_-$ are even in $\lambda$. For the electrode charge, the SCGF reads
\begin{equation}
	\alpha(\lambda)\underset{\lambda\to0}{=}\frac{1}{2}K_2\lambda^2+\frac{1}{24}K_4\lambda^4+\mathcal{O}(\lambda^6),
\end{equation}
with $K_2=\lim\langle Q_\tau^2\rangle_c/(\Acal\tau)$ and $K_4=\lim\langle Q_\tau^4\rangle_c/(\Acal\tau)$.

\section{Order 1 in \texorpdfstring{$\lambda$}{lambda}: charge profiles and variance of \texorpdfstring{$Q_\tau$}{Q}}
\label{SM_linear}

\subsection{Charge density profiles}

At $\lambda=0$, the optimal profile is the equilibrium one: $q_\pm=n$, $J_\pm=0$, hence $u_\pm=\phi=\chi=c_\pm=0$. At first order in $\lambda$, two symmetries simplify the problem:
\begin{itemize}
    \item \emph{Exchange of the species combined with $\lambda\to-\lambda$} (Sec.~\ref{SM_charge}): the charge quantities ($\rho_c$, $\phi$, $\chi$, $u_+-u_-$, $c_+-c_-$) are odd in $\lambda$, and the mass quantities ($\rho_m$, $u_++u_-$, $c_++c_-$) are even. At order $\lambda$, the mass density is therefore unaffected, and $u_\pm=\pm\lambda u$, $q_\pm=n\pm\lambda\rho_c^{(1)}/(2z)$, with $\rho_c=\lambda\rho_c^{(1)}$, $\phi=\lambda\phi^{(1)}$, $\chi=\lambda\chi^{(1)}$.
    \item \emph{Mirror symmetry $x\to-x$ combined with the exchange of the species}, which leaves $Q_\tau$, hence $\lambda$, unchanged: $u$ is even in $x$, while $\rho_c^{(1)}$, $\phi^{(1)}$ and $\chi^{(1)}$ are odd. Integrating Eq.~\eqref{eqS_EL2} for $u_+$ over the cell and using $u_+(\pm L/2)=0$ gives $c_+^{(1)}=\frac{1}{L}\int\dd x\,z\left[\frac{x}{L}-\beta\chi^{(1)}\right]=0$, the integrand being odd; similarly, $c_-^{(1)}=0$.
\end{itemize}
Eqs.~\eqref{eqS_EL1}-\eqref{eqS_EL2} then become
\begin{align}
    D\,u'&=z\left[\frac{x}{L}-\beta\chi^{(1)}\right],\label{eqS_lin_u}\\
    -\varepsilon\chi^{(1)\prime\prime}&=2Dzn\,u',\label{eqS_lin_chi}\\
    \rho_c^{(1)\prime}&=4zn\,u-\varepsilon\kappa^2\phi^{(1)\prime},\label{eqS_lin_q}\\
    -\varepsilon\phi^{(1)\prime\prime}&=\rho_c^{(1)},\label{eqS_lin_phi}
\end{align}
where Eqs.~\eqref{eqS_lin_u} and \eqref{eqS_lin_q} come from Eqs.~\eqref{eqS_EL2} and \eqref{eqS_EL1}, and Eqs.~\eqref{eqS_lin_chi} and \eqref{eqS_lin_phi} from the equations on $\chi$ and $\phi$,
with boundary conditions
\begin{equation}
	u(\pm L/2)=\chi^{(1)}(\pm L/2)=\phi^{(1)}(\pm L/2)=0.
\end{equation}
Integrating Eq.~\eqref{eqS_lin_chi}, $\varepsilon\chi^{(1)\prime}=-2Dzn\,u+k_0$, with $k_0=(2Dzn/L)\int\dd x\,u$ since $\chi^{(1)}(\pm L/2)=0$. Then, differentiating Eq.~\eqref{eqS_lin_u}, $-u''+\kappa^2u=b$, with $b=(\beta zk_0/\varepsilon-z/L)/D$, so that
\begin{equation}
    u(x)=\frac{b}{\kappa^2}\left[1-\frac{\cosh\kappa x}{\cosh(\kappa L/2)}\right],\qquad b=-\frac{z\kappa}{2D\tanh(\kappa L/2)}.
    \label{eqS_u1}
\end{equation}
Eliminating $\rho_c^{(1)}$ between Eqs.~\eqref{eqS_lin_q} and \eqref{eqS_lin_phi} gives $\phi^{(1)\prime\prime\prime}-\kappa^2\phi^{(1)\prime}=-(4zn/\varepsilon)u$, whose odd solution is
\begin{equation}
    \phi^{(1)}=\frac{2znb}{\varepsilon\kappa^4}\left[2x+\frac{x\cosh\kappa x}{\cosh(\kappa L/2)}-\frac{3L}{2}\frac{\sinh\kappa x}{\sinh(\kappa L/2)}\right],
    \label{phi_order1}
\end{equation}
and the optimal charge density is
\begin{equation}
    \rho_c^{(1)}=\frac{\varepsilon\kappa}{\beta D\tanh(\kappa L/2)}\left[\frac{x\cosh\kappa x}{2\cosh(\kappa L/2)}+\frac{\sinh\kappa x}{\kappa\cosh(\kappa L/2)}-\frac{3L}{4}\frac{\sinh\kappa x}{\sinh(\kappa L/2)}\right].
    \label{eqS_rhoc1}
\end{equation}

\subsection{Variance of $Q_\tau$}

We recall that the SCGF is given by Eq.~\eqref{eqS_alpha}, $\alpha(\lambda)=\lambda\,\Omega[q]-\gamma_0[q]$, with $\Omega[q]=-\frac{1}{L}\int\dd x\,x\,\rho_c$ and $\gamma_0=\sum_\pm\int\dd x\,Dq_\pm u_\pm^2$. With the first-order profiles, $\lambda\,\Omega[q]=-\frac{\lambda^2}{L}\int\dd x\,x\,\rho_c^{(1)}$ and $\gamma_0=2Dn\lambda^2\int\dd x\,u^2+\mathcal{O}(\lambda^3)$, so that, since $\alpha$ is even in $\lambda$,
\begin{equation}
    \alpha(\lambda)=\lambda^2\left[-\frac{1}{L}\int\dd x\,x\,\rho_c^{(1)}-2Dn\int\dd x\,u^2\right]+\mathcal{O}(\lambda^4),
    \qquad
    K_2=\alpha''(0)=2\left[-\frac{1}{L}\int\dd x\,x\,\rho_c^{(1)}-2Dn\int\dd x\,u^2\right].
\end{equation}
The two integrals are elementary:
\begin{equation}
    -\frac{1}{L}\int\dd x\,x\,\rho_c^{(1)}=\frac{\varepsilon}{\beta D\kappa^2L}F\!\left(\frac{\kappa L}{2}\right),\qquad 2Dn\int\dd x\,u^2=\frac{\varepsilon}{2\beta D\kappa^2L}F\!\left(\frac{\kappa L}{2}\right),
\end{equation}
so that
\begin{equation}
    K_2=\frac{\varepsilon}{\beta D\kappa^2L}\,F\!\left(\frac{\kappa L}{2}\right)=\frac{nz^2L^3}{D}\frac{F(y)}{8y^4},\qquad F(y)=y\coth y\left(3y\coth y-3-y\tanh y\right),\qquad y=\frac{\kappa L}{2}.
    \label{eqS_K}
\end{equation}
This is the result given in Eq.~\eqref{L-eq_K} of the main text.

The variance depends on the cell width only through $\kappa L$, and two limits are physically transparent: thin cells ($\kappa L\ll1$), in which the Debye length exceeds the cell width, so that the ions barely interact, and thick cells ($\kappa L\gg1$), in which the bulk is electroneutral and the charge is stored in the Debye layers.
\begin{itemize}
    \item \emph{Thin cells}: In the limit $\kappa L\to 0$, i.e. $y\to 0$:  $F(y)\simeq\frac{4}{15}y^4$ and $K_2\simeq nz^2L^3/(30D)$. This is the result for independent ions. Indeed, for $\kappa L\ll1$, the electrostatic term in the current, $\varepsilon\kappa^2\phi'$, is negligible compared to the diffusive one, and the $2nL\Acal$ ions diffuse independently between the reflecting walls. From Eq.~\eqref{eqS_Q}, $Q(t)=-\frac{1}{L}\sum_kz_kx_k(t)$, where the sum runs over the ions, so that, the ions being uncorrelated,
\begin{equation}
    K_2=\lim_{\tau\to\infty}\frac{\langle Q_\tau^2\rangle_c}{\Acal\tau}=2nL\,\frac{z^2}{L^2}\;2\int_0^\infty\dd t\,\langle x(0)x(t)\rangle,
\end{equation}
where $\langle x(0)x(t)\rangle$ is the position correlation function of a single Brownian particle between reflecting walls at $\pm L/2$, starting from the uniform distribution. Its propagator is \cite{Gardiner1985}
\begin{equation}
    p(x,t|x_0)=\frac{1}{L}+\frac{2}{L}\sum_{k\geq1}\cos\frac{k\pi(x+L/2)}{L}\cos\frac{k\pi(x_0+L/2)}{L}\,\ex{-k^2\pi^2Dt/L^2},
\end{equation}
and, with $\int\dd x\,x\cos[k\pi(x+L/2)/L]=L^2[(-1)^k-1]/(k^2\pi^2)$, only the odd modes contribute:
\begin{equation}
    \langle x(0)x(t)\rangle=\frac{1}{L}\int\dd x\,\dd x_0\;x\,x_0\,p(x,t|x_0)=\sum_{k\ {\rm odd}}\frac{8L^2}{\pi^4k^4}\ex{-k^2\pi^2Dt/L^2}.
\end{equation}
Integrating over time yields $2\int_0^\infty\dd t\,\langle x(0)x(t)\rangle=\sum_{k\ {\rm odd}}16L^4/(\pi^6Dk^6)=L^4/(60D)$, hence $K_2=nz^2L^3/(30D)$.
    \item \emph{Thick cells}: In the limit $\kappa L \to \infty$, i.e. $y\to \infty$: $F(y)\simeq2y^2-3y$, $K_2\simeq\frac{\varepsilon L}{2\beta D}\left(1-\frac{3}{\kappa L}\right)$. The leading term is $K_2=2\kB T\,RC_{\rm dl}^2$, the Johnson--Nyquist noise of an RC circuit, with the bulk resistance $R=L/\sigma$, $\sigma=\varepsilon D\kappa^2$, and the capacitance of the two Debye layers in series, $C_{\rm dl}=\varepsilon\kappa/2$.
\end{itemize}

\subsection{Agreement with the Gaussian (Debye-H\"uckel) theory }

The same variance follows from the linearized (Debye--H\"uckel) stochastic dynamics, and agrees with the numerical solution of the full equations. This linearization around a uniform state is the level of description of most recent analytical treatments of electrolyte dynamics based on stochastic density functional theory, which rely on similar assumptions. It captures the Gaussian fluctuations only. 

For the charge density $\rho_c=z(\rho_+-\rho_-)$, Eq.~\eqref{eqS_spnp} gives, at linear order around $\rho_\pm=n$ and for $V=0$,
\begin{equation}
    \partial_t\rho_c = -J_c',
    \qquad
    J_c = -D\rho_c' - D\varepsilon\kappa^2\varphi' + \eta,
    \qquad
    \langle\eta(x,t)\eta(x',t')\rangle = \frac{4Dz^2n}{\Acal}\,\delta(x-x')\delta(t-t'),
    \label{eqS_DH_dynamics}
\end{equation}
with $\eta=z(\xi_+-\xi_-)$, $-\varepsilon\varphi''=\rho_c$, $\varphi(\pm L/2,t)=0$, and $J_c(\pm L/2,t)=0$.  The mass density decouples and does not contribute to $Q_\tau$.

Since only $Q_\tau$ matters, we integrate Eq.~\eqref{eqS_DH_dynamics} over $[0,\tau]$. We define $R(x)=\int_0^\tau\dd t\,\rho_c$, $\Phi(x)=\int_0^\tau\dd t\,\varphi$ and $H(x)=\int_0^\tau\dd t\,\eta$, which is a Gaussian white noise in $x$ with variance $4Dz^2n\tau/\Acal$. Integrating the continuity equation over time and then over space from the wall at $x=-L/2$, where $J_c$ vanishes, gives $\int_0^\tau\dd t\,J_c = -\int_{-L/2}^x\dd y\,[\rho_c(y,\tau)-\rho_c(y,0)]$. This quantity remains bounded as $\tau\to\infty$ (it is of order $\tau^0$), whereas $R$, $\Phi$ and $H$ have fluctuations that grow as $\sqrt\tau$, and it can be neglected. Integrating the expression of $J_c$ over time thus gives $-DR'-D\varepsilon\kappa^2\Phi'+H\simeq0$, so that, up to terms of order $\tau^0$ and with $R=-\varepsilon\Phi''$,
\begin{equation}
    -\varepsilon\Phi''' + \varepsilon\kappa^2\Phi' = \frac{H}{D},
    \qquad
    \int\dd x\,\Phi' = 0,\qquad \Phi'(L/2)=\Phi'(-L/2).
    \label{eqS_DH_static}
\end{equation}
The two conditions follow from $\Phi(\pm L/2)=0$ (imposed potential) which gives $\int\dd x\,\Phi'=\Phi(L/2)-\Phi(-L/2)=0$, and from $\int\dd x\,R=0$ (electroneutrality), which gives $-\varepsilon[\Phi'(L/2)-\Phi'(-L/2)]=0$. From Sec.~\ref{SM_charge}, the time-integrated charge is $Q_\tau=\Acal\varepsilon\Phi'(L/2)$, i.e. it is given by the time-integrated electric field at the electrode. The problem is now static and linear in $H$.

We solve Eq.~\eqref{eqS_DH_static} for $\mathcal{E}\equiv\Phi'$. The solution of $-\mathcal{E}''+\kappa^2\mathcal{E}=H/(\varepsilon D)$ is
\begin{equation}
    \mathcal{E}(x) = \mathcal{E}_p(x)+ A\cosh\kappa x + B\sinh\kappa x,\qquad\text{with particular solution }\mathcal{E}_p(x)\equiv\frac{1}{2\varepsilon D\kappa}\int\dd y\;\ex{-\kappa|x-y|}H(y).
\end{equation}
 Since $Q_\tau=\Acal\varepsilon\mathcal{E}(L/2)=\frac{\Acal\varepsilon}{2}[\mathcal{E}(L/2)+\mathcal{E}(-L/2)]$, $B$ drops out: only the even part of $\mathcal{E}$ is needed,
\begin{equation}
    \frac{Q_\tau}{\Acal\varepsilon}=\frac{1}{2}\left[\mathcal{E}_p(L/2)+\mathcal{E}_p(-L/2)\right]+A\cosh\frac{\kappa L}{2}.
\end{equation}
Using $\ex{-\kappa(L/2-y)}+\ex{-\kappa(L/2+y)}=2\ex{-\kappa L/2}\cosh\kappa y$ and $\int\dd x\,\ex{-\kappa|x-y|}=[2-2\ex{-\kappa L/2}\cosh\kappa y]/\kappa$ for $|y|<L/2$, one writes
\begin{eqnarray}
    \frac{\mathcal{E}_p(L/2)+\mathcal{E}_p(-L/2)}{2}&=&\frac{\ex{-\kappa L/2}}{2\varepsilon D\kappa}\int\dd y\,\cosh(\kappa y)H(y), \\
    \int\dd x\,\mathcal{E}_p&=&\frac{1}{\varepsilon D\kappa^2}\int\dd y\left[1-\ex{-\kappa L/2}\cosh\kappa y\right]H(y). \label{int_psip}
\end{eqnarray}
The condition $\int\dd x\,\mathcal{E}=0$ (in which the odd term $B\sinh\kappa x$ does not contribute), together with Eq. \eqref{int_psip}, gives $A=-\kappa\int\dd x\,\mathcal{E}_p/[2\sinh(\kappa L/2)]$. Gathering the terms and using $\ex{-\kappa L/2}[1+\coth(\kappa L/2)]=1/\sinh(\kappa L/2)$,
\begin{equation}
    Q_\tau = -\frac{\Acal}{2D\kappa\tanh(\kappa L/2)}\int\dd x\left[1-\frac{\cosh\kappa x}{\cosh(\kappa L/2)}\right]H(x) + \dots
    \label{eqS_DH_Q}
\end{equation}
$Q_\tau$ is thus a Gaussian variable, linear in $H$. With $\langle H(x)H(y)\rangle=(4Dz^2n\tau/\Acal)\,\delta(x-y)$,
\begin{equation}
    \langle Q_\tau^2\rangle_c=\frac{\Acal^2}{4D^2\kappa^2\tanh^2(\kappa L/2)}\,\frac{4Dz^2n\tau}{\Acal}\int\dd x\left[1-\frac{\cosh\kappa x}{\cosh(\kappa L/2)}\right]^2,
\end{equation}
and, after elementary integrations, 
\begin{equation}
    K_2 = \lim_{\tau\to\infty}\frac{\langle Q_\tau^2\rangle_c}{\Acal\tau}
    = \frac{nz^2L}{D\kappa^2\tanh^2(\kappa L/2)}\left[1-\frac{3\tanh(\kappa L/2)}{\kappa L}+\frac{1}{2\cosh^2(\kappa L/2)}\right]
    = \frac{\varepsilon}{\beta D\kappa^2L}\,F\!\left(\frac{\kappa L}{2}\right),
    \label{eqS_DH_K}
\end{equation}
where the last equality follows from $nz^2=\varepsilon\kappa^2/(2\beta)$ and from $1/\tanh^2y-1=1/\sinh^2y$, with $y=\kappa L/2$. This is Eq.~\eqref{eqS_K}. The Gaussian theory thus gives the exact variance, which only involves the first-order profiles; it predicts, however, $K_4=0$: the non-Gaussian statistics of $Q_\tau$ stem from the nonlinearities of the full equations (Sec.~\ref{SM_order2}).

\section{Order 2 in \texorpdfstring{$\lambda$}{lambda}: mass profiles and kurtosis of \texorpdfstring{$Q_\tau$}{Q}}
\label{SM_order2}

\subsection{Mass density profiles}

At order $\lambda^2$, only the mass density is affected: $q_\pm^{(2)}=\frac{1}{2}\rho_m^{(2)}$, $u_\pm^{(2)}=v$, $c_\pm^{(2)}=c^{(2)}$, with
\begin{equation}
    D\,v'=-Du^2+\beta Dz\,u\,\phi^{(1)\prime}-c^{(2)},\quad v(\pm L/2)=0,\qquad
    \rho_m^{(2)\prime}=4n\,v+\frac{\rho_c^{(1)}}{z}\left(2u-\beta z\phi^{(1)\prime}\right),\quad\int\dd x\,\rho_m^{(2)}=0.
    \label{eqS_order2}
\end{equation}
These equations are linear and sourced by the first-order fields. With $\beta z\phi^{(1)\prime}=2u-\rho_c^{(1)\prime}/(2zn)$, they integrate into
\begin{equation}
    \rho_m^{(2)}(x)=4n\int_{-L/2}^x\dd y\,(x-y)\left[u^2-\frac{u\,\rho_c^{(1)\prime}}{2zn}\right]_y-\frac{2nc^{(2)}}{D}\left(x+\frac{L}{2}\right)^2+\frac{[\rho_c^{(1)}(x)]^2}{4z^2n}+\mathrm{const},
\end{equation}
with $c^{(2)}=-\frac{D}{L}\int\dd x\,(u^2-\beta zu\phi^{(1)\prime})=\frac{z^2L^2}{D}\frac{3(2y^2\cosh y-y\sinh y-\sinh^2y\cosh y)}{64y^3\sinh^3y}$. Explicitly, with $y=\kappa L/2$,
\begin{multline}
    \rho_m^{(2)}(x) = \frac{nz^2}{D^2\kappa^4\tanh^2y}\Bigg[\left(\frac{1}{2}+\frac{3\tanh y}{8y}\right)\kappa^2x^2 + \frac{\kappa^2x^2\cosh2\kappa x}{8\cosh^2y} + \frac{\kappa x\sinh\kappa x}{\cosh y} - \frac{3\,(2y\coth y-1)}{8\cosh^2y}\,\kappa x\sinh2\kappa x\\
    - \left(\frac{3y}{\sinh y}+\frac{1}{\cosh y}\right)\cosh\kappa x + \frac{3}{8}\left(\frac{3y^2}{\sinh^2y}-\frac{3y}{\sinh y\cosh y}+\frac{1}{\cosh^2y}\right)\cosh2\kappa x\\
    + \frac{5}{2} - \frac{y^2}{6} + \frac{7\tanh y}{4y} + \frac{1}{8\cosh^2y} - \frac{y}{8}\left(5\coth y+\frac{1}{\sinh y\cosh y}\right)\Bigg].
    \label{eqS_rhom2}
\end{multline}
It consists of a bulk part, quadratic in $x$ (depletion of the centre), and, for $\kappa L\gg1$, of contributions localized within a few $\kappa^{-1}$ of the walls, where counter-ions accumulate.

\subsection{Fourth cumulant of $Q_\tau$}

Thanks to the quadratic error of the variational principle (Sec.~\ref{SM_var}), the profiles $q_\pm=n\pm\frac{\lambda}{2z}\rho_c^{(1)}+\frac{\lambda^2}{2}\rho_m^{(2)}$, which satisfy the constraints exactly and differ from the optimum by $\mathcal{O}(\lambda^3)$, give $\alpha$ exactly to order $\lambda^4$. On these profiles, $\lambda a=K_2\lambda^2$ exactly, so that $K_4=-24\gamma_0^{(4)}$, where $\gamma_0^{(4)}$ is the coefficient of $\lambda^4$ in
\begin{equation}
    \gamma_0=\frac{D}{4}\sum_\pm\int\dd x\,\frac{f_\pm^2}{q_\pm},\qquad f_\pm\equiv q_\pm'\pm\beta zq_\pm\phi'
\end{equation}
[Eq.~\eqref{eqS_alpha}, with $J_\pm=-Df_\pm$]. The potential created by these profiles is exactly $\phi=\lambda\phi^{(1)}$, and, with $\psi^{(1)}\equiv\beta z\phi^{(1)\prime}=2u-\rho_c^{(1)\prime}/(2zn)$,
\begin{equation}
    f_\pm=\pm2nu\,\lambda+\frac{1}{2}\left(\rho_m^{(2)\prime}+\frac{\rho_c^{(1)}\psi^{(1)}}{z}\right)\lambda^2\pm\frac{1}{2}\rho_m^{(2)}\psi^{(1)}\,\lambda^3,
\end{equation}
where we used $\rho_c^{(1)\prime}/(2z)+n\psi^{(1)}=2nu$ at first order. Expanding $1/q_\pm=n^{-1}[1\mp\lambda\rho_c^{(1)}/(2zn)+\lambda^2((\rho_c^{(1)})^2/(4z^2n^2)-\rho_m^{(2)}/(2n))+\dots]$ and collecting the terms of order $\lambda^4$, the odd terms cancel between the two species, and
\begin{equation}
    K_4=-\frac{12D}{n}\int\dd x\left[\frac{1}{4}\left(\rho_m^{(2)\prime}+\frac{\rho_c^{(1)}\psi^{(1)}}{z}\right)^2-\frac{u\rho_c^{(1)}}{z}\left(\rho_m^{(2)\prime}+\frac{\rho_c^{(1)}\psi^{(1)}}{z}\right)+\frac{u^2(\rho_c^{(1)})^2}{z^2}+2nu\left(\psi^{(1)}-u\right)\rho_m^{(2)}\right].
    \label{eqS_K4_int}
\end{equation}
The first three terms form a perfect square, $\frac{1}{4}[\rho_m^{(2)\prime}+\rho_c^{(1)}(\psi^{(1)}-2u)/z]^2=4n^2v^2$, where we used $\psi^{(1)}-2u=-\rho_c^{(1)\prime}/(2zn)$ and Eq.~\eqref{eqS_order2}. Hence the compact form
\begin{equation}
    K_4=-24D\int\dd x\left[2n\,v^2+u\left(\beta z\phi^{(1)\prime}-u\right)\rho_m^{(2)}\right].
    \label{eqS_K4_compact}
\end{equation}
The integrand is a combination of terms $x^p\ex{m\kappa x}$, and
\begin{equation}
    K_4=\frac{nz^4L^7}{D^3}\frac{\mathcal{N}(y)}{y^8S^7},
    \label{eqS_K4}
\end{equation}
with $S=\sinh y$, $C=\cosh y$, $y=\kappa L/2$, and
\begin{multline}
    \mathcal{N}(y)=\frac{1}{98304}\Big\{3072y^4S^7+1680y^2S^7+12096S^7-1152y^4S^5+84y^2S^5+12096S^5+4032y^4S^3+717y^2S^3+8424y^4S\\
    -C\left[12096y^3S^6-28366yS^6+42624y^3S^4-26391yS^4+7488y^5S^2+39852y^3S^2+7776y^5\right]\Big\}.
    \label{eq_K4_N}
\end{multline}
This expression has a simple structure: up to the factor $1/98304$, $\mathcal{N}$ is the sum of $S$ times a polynomial in $S^2$ and of $yC$ times another polynomial in $S^2$,
\begin{equation}
    \mathcal{N}(y)=\frac{1}{98304}\bigg[S\sum_{k=0}^{3}a_k(y)\,S^{2k}-yC\sum_{k=0}^{3}b_k(y)\,S^{2k}\bigg],
\end{equation}
whose coefficients are even polynomials in $y$, of degree at most 4:
\begin{equation}
\begin{aligned}
    a_3&=3072y^4+1680y^2+12096,&\qquad b_3&=12096y^2-28366,\\
    a_2&=-1152y^4+84y^2+12096,& b_2&=42624y^2-26391,\\
    a_1&=4032y^4+717y^2,& b_1&=7488y^4+39852y^2,\\
    a_0&=8424y^4,& b_0&=7776y^4.
\end{aligned}
\end{equation}
For $\kappa L\gg1$, the dominant term is $3072\,y^4S^7/98304=y^4S^7/32$, which gives the thick-cell limit below.
In the limits of thin and thick cells, Eq.~\eqref{eqS_K4} gives
\begin{equation}
    K_4\underset{\kappa L\ll1}{\simeq}-\frac{59}{207900}\frac{nz^4L^7}{D^3},\qquad K_4\underset{\kappa L\gg1}{\simeq}\frac{nz^4L^3}{2D^3\kappa^4}\left[1-\frac{63}{8\kappa L}+\dots\right].
\end{equation}
$K_4$ changes sign at $\kappa L\simeq3.747$, the root of $\mathcal{N}(\kappa L/2)=0$. The normalized fourth cumulant $K_4/K_2^2$ increases monotonically from $-59\cdot900/207900\simeq-0.255$ to $1/2$ (in units of $L/(nD)$).

Setting $\rho_m^{(2)}=0$ in Eq.~\eqref{eqS_K4_int} gives the fourth cumulant obtained by restricting the maximization to profiles in which the mass density remains uniform, i.e. the salt does not relax. It is negative for all $\kappa L$. Since $\alpha$ is a maximum over the profiles, the relaxation of the ions can only increase $K_4$: the positive $K_4$ of thick cells is due to the recruitment of counter-ions into the Debye layers.

\section{Instantaneous charge}
\label{SM_static}

In this section, we consider the instantaneous charge $Q$ of the electrode. Its cumulants follow exactly from the differential capacitance, and its fourth cumulant also changes sign as $\kappa L$ increases, but at a different value than that of the time-integrated charge ($\kappa L\simeq5.70$ instead of $3.75$).

\subsection{Cumulants of the instantaneous charge}

We first recall the relation between the cumulants of the instantaneous charge and the differential capacitance~\cite{Limmer2013,Scalfi2020}.  The instantaneous ionic charge is defined as $Q=-\frac{1}{L}\sum_kz_kx_k$ [Eq.~\eqref{eqS_Q}], where $z_k$ and $x_k$ are the charges and positions of the ions. When the potentials $\pm V$ are imposed, the external potential $2Vx/L$ contributes $\sum_k z_k\,2Vx_k/L=-2VQ$ to the energy, while the other terms (interactions between the ions, including the images in the electrodes) do not depend on $V$. The probability to observe a given instantaneous charge when the potentials $\pm V$ are applied can then be written as
\begin{equation}
	P_V(Q) =\frac{P_0(Q)\,\ex{sQ}}{\langle\ex{sQ}\rangle_0},\qquad s=2\beta V.
\end{equation}
We will denote by $\langle \cdot\rangle_V$ the average taken with weight $P_V$. Hence $\ln\langle\ex{sQ}\rangle_0$ is the cumulant generating function of $Q$ at $V=0$, and $\partial_s\ln\langle\ex{sQ}\rangle_0=\langle Q\rangle_V$. Since $\partial_s=(\kB T/2)\partial_V$, one gets the following expression for the $n$-th cumulant
\begin{equation}
    \langle Q^n\rangle_c=\left(\frac{\kB T}{2}\right)^{n-1}\left.\frac{\partial^{n-1}\langle Q\rangle_V}{\partial V^{n-1}}\right|_{V=0}.
\end{equation}
With $\Delta\Psi=2V$ and the ionic contribution to the differential capacitance per unit area, $C(\Delta\Psi)\equiv\Acal^{-1}\partial\langle Q\rangle/\partial\Delta\Psi$,
\begin{equation}
    \frac{\langle Q^2\rangle_c}{\Acal}=\kB T\,C(0),\qquad\frac{\langle Q^4\rangle_c}{\Acal}=(\kB T)^3C''(0).
\end{equation}
These relations are exact.

\subsection{Differential capacitance}

We now compute $C$ in the weak-noise limit $\Acal\to\infty$, in which $\langle Q\rangle_V/\Acal$ is given by the mean-field (Poisson--Boltzmann) profiles. Since the walls are impermeable, the numbers of ions are fixed, and the equilibrium profiles at voltage $V$ read
\begin{equation}
    q_\pm(x)=\frac{nL\,\ex{\mp\beta z\phi(x)}}{\int\dd x'\,\ex{\mp\beta z\phi(x')}}
    \label{eqS_PB}
\end{equation}
where $\phi$ solves Poisson's equation $ -\varepsilon\phi''=z(q_+-q_-)$ with boundary conditions $\phi(\pm L/2)=\pm V$. Multiplying Poisson's equation by $x$ and integrating by parts as in Sec.~\ref{SM_charge}, the ionic charge is given by the field at the electrode:
\begin{equation}
    \frac{\langle Q\rangle_V}{\Acal}=-\frac{z}{L}\int\dd x\;x\,(q_+-q_-)=\varepsilon\left[\phi'(L/2)-\frac{2V}{L}\right],
\end{equation}
the second term removing the contribution of the bare capacitor. Since $\langle Q\rangle_V$ is odd in $V$, we expand $\phi=V\phi_1+V^3\phi_3+\mathcal{O}(V^5)$, where $\phi_1$ and $\phi_3$ are odd in $x$. With $\Delta\Psi=2V$,
\begin{equation}
    \frac{\langle Q\rangle_V}{\Acal}=\varepsilon\left[\phi_1'(L/2)-\frac{2}{L}\right]V+\varepsilon\,\phi_3'(L/2)\,V^3+\dots,
\end{equation}
and, since $C=\Acal^{-1}\partial\langle Q\rangle_V/\partial\Delta\Psi=(2\Acal)^{-1}\partial\langle Q\rangle_V/\partial V$,
\begin{equation}
    C(0)=\frac{\varepsilon}{2}\left[\phi_1'(L/2)-\frac{2}{L}\right],\qquad C''(0)=\frac{3\varepsilon}{4}\,\phi_3'(L/2).
\end{equation}
We now expand the Poisson--Boltzmann equation in powers of $V$. Since $\phi$ is odd in $x$, $\int\dd x\,\phi=\int\dd x\,\phi^3=0$, and $\int\dd x\,\ex{\mp\beta z\phi}=L+\frac{\beta^2z^2}{2}\int\dd x\,\phi^2+\mathcal{O}(V^4)$. Expanding the exponentials to third order,
\begin{equation}
    z(q_+-q_-)=-2\beta z^2n\left[\phi+\frac{\beta^2z^2}{6}\phi^3-\frac{\beta^2z^2}{2L}\,\phi\int\dd x\,\phi^2\right]+\mathcal{O}(V^5),
\end{equation}
and, with $\kappa^2=2\beta z^2n/\varepsilon$, Poisson's equation gives, order by order in $V$,
\begin{align}
    &\phi_1''=\kappa^2\phi_1,&&\phi_1(\pm L/2)=\pm1,\\
    &\phi_3''-\kappa^2\phi_3=\kappa^2\beta^2z^2\left[\frac{\phi_1^3}{6}-\frac{\phi_1}{2L}\int\dd x\,\phi_1^2\right],&&\phi_3(\pm L/2)=0.\label{eqS_PB3}
\end{align}

At linear order, the solution is $\phi_1=\sinh\kappa x/\sinh(\kappa L/2)$, and $\phi_1'(L/2)=\kappa\coth(\kappa L/2)$, so that $C(0)=\frac{\varepsilon\kappa}{2}\left[\coth\frac{\kappa L}{2}-\frac{2}{\kappa L}\right]$.
At third order, we do not need to solve Eq.~\eqref{eqS_PB3} to compute $C''(0)$, only $\phi_3'(L/2)$. We multiply Eq.~\eqref{eqS_PB3} by $\phi_1$, which solves the homogeneous equation, and integrate over the cell. Integrating by parts twice, with $\phi_3(\pm L/2)=0$ and $\phi_1(\pm L/2)=\pm1$, the left-hand side gives $\int\dd x\,(\phi_3''\phi_1-\phi_3\phi_1'')=\phi_3'(L/2)+\phi_3'(-L/2)=2\phi_3'(L/2)$, hence
\begin{equation}
    \phi_3'(L/2)=\frac{\kappa^2\beta^2z^2}{2}\left[\frac{1}{6}\int\dd x\,\phi_1^4-\frac{1}{2L}\left(\int\dd x\,\phi_1^2\right)^2\right].
\end{equation}
With $\int\dd x\,\phi_1^2=\frac{L}{2\sinh^2(\kappa L/2)}\left[\frac{\sinh\kappa L}{\kappa L}-1\right]$ and $\int\dd x\,\phi_1^4=\frac{L}{8\sinh^4(\kappa L/2)}\left[\frac{\sinh2\kappa L}{2\kappa L}-\frac{4\sinh\kappa L}{\kappa L}+3\right]$,
\begin{equation}
    C''(0)=\frac{\varepsilon\kappa^2\beta^2z^2L}{128\sinh^4(\kappa L/2)}\left[\frac{\sinh2\kappa L}{2\kappa L}+\frac{8\sinh\kappa L}{\kappa L}-\frac{6\sinh^2\kappa L}{(\kappa L)^2}-3\right].
    \label{eqS_C2}
\end{equation}
The fourth cumulant of $Q$ changes sign when the bracket vanishes, at $\kappa L\simeq5.699$.

\section{Optimal profiles are not equilibrium profiles at a voltage}
\label{SM_nomap}

One may ask whether the optimal profiles obtained at $V=0$ and $\lambda\neq0$ coincide with equilibrium profiles at some voltage $V(\lambda)$. They do not, and the difference is visible both on the charge density, at order $\lambda$, and on the mass density, at order $\lambda^2$.

\subsection{Charge density}

\textbf{Profiles at a nonzero voltage.} We now solve the linearized dynamics~\eqref{eqS_DH_dynamics} at $\lambda=0$, with the potentials $\pm V$ imposed at the electrodes, $\varphi(\pm L/2,t)=\pm V$. Averaging over the noise, the mean charge density in the stationary state carries no flux, $J_c=0$, i.e. $\rho_c'=-\varepsilon\kappa^2\varphi'$, with $-\varepsilon\varphi''=\rho_c$ and $\int\dd x\,\rho_c=0$. Hence $\rho_c=-\varepsilon\kappa^2\varphi$, the integration constant vanishing by symmetry, and $\varphi''=\kappa^2\varphi$, so that
\begin{equation}
    \phi_V(x)=V\,\frac{\sinh\kappa x}{\sinh(\kappa L/2)},\qquad \rho_{c,V}(x)=-\varepsilon\kappa^2V\,\frac{\sinh\kappa x}{\sinh(\kappa L/2)}.
    \label{eqS_profV}
\end{equation}

\textbf{Comparison with the optimal profiles.} At a voltage, the charge density is $\rho_{c,V}\propto V\sinh\kappa x$ [Eq.~\eqref{eqS_profV}], the nonlinear corrections being of order $V^3$. The optimal profile $\rho_c^{(1)}$ [Eq.~\eqref{eqS_rhoc1}] contains, in addition, a term $\propto x\cosh\kappa x$, and the potential $\phi^{(1)}$ [Eq. \eqref{phi_order1}] contains a term linear in $x$: a field persists in the bulk, where $u$ [Eq.~\eqref{eqS_u1}] tends to the nonzero constant $b/\kappa^2$, whereas at equilibrium $u=0$ everywhere and the field is screened. Since $x\cosh\kappa x$ is not proportional to $\sinh\kappa x$, no choice of $V$ reproduces $\rho_c^{(1)}$, which is enough to rule out an exact mapping. The voltage can be chosen to reproduce the mean charge, but not the profile, nor the cost to maintain it.

\subsection{Mass density}

\textbf{Profiles at a nonzero voltage.} The mass density does not respond at linear order: in the linearized dynamics, it decouples from the charge density. Its first correction is of order $V^2$ and follows from the Boltzmann distribution, $q_\pm\propto\ex{\mp\beta z\phi_V}$ (Sec.~\ref{SM_static}). Expanding to second order, with $\rho_{c,V}\simeq-2\beta z^2n\phi_V$,
\begin{equation}
    \rho_{m,V}(x)-2n=n\beta^2z^2\phi_V^2+\mathrm{const}=\frac{\rho_{c,V}(x)^2}{4z^2n}+\mathrm{const},
    \label{eqS_rhomV}
\end{equation}
where the constant ensures $\int\dd x\,(\rho_{m,V}-2n)=0$.

\textbf{Comparison with the optimal profiles.} At equilibrium, for any voltage, the excess of salt is the local function $\rho_c^2/(4z^2n)$ of the charge density [Eq.~\eqref{eqS_rhomV}]. On the optimal path, Eq.~\eqref{eqS_order2} gives $\rho_m^{(2)\prime}=4n\,v+[(\rho_c^{(1)})^2]'/(4z^2n)$, i.e.
\begin{equation}
    \rho_m^{(2)}(x)=\frac{[\rho_c^{(1)}(x)]^2}{4z^2n}+4n\int_{-L/2}^x\dd y\,v(y)+\mathrm{const}.
\end{equation}
The first term is the equilibrium relation. The second one is nonlocal, and comes from $v=u_\pm^{(2)}\neq0$, a force that acts in the same direction on both species, $u_++u_-=2\lambda^2v$. No electric potential, which acts with opposite signs on cations and anions, can produce it. This term contains a contribution quadratic in $x$, which depletes the bulk [Fig.~\ref{L-fig_prof}(b) of the main text], whereas at equilibrium the bulk density is uniform. It is also the term responsible for the positive $K_4$ of thick cells: freezing the mass density gives a negative $K_4$ for all $\kappa L$ (Sec.~\ref{SM_order2}).

\section{Full large deviations in thin and thick cells}
\label{SM_full}

\subsection{Thin cells: independent ions}
\label{SM_thin}

We consider the limit $\kappa L\to0$ at fixed (rescaled) tilt $\hat\lambda=\lambda zL^2/D$. In Poisson's equation written in units of $L$ and $n$, $\beta z\phi$ is proportional to $(\kappa L)^2$, and so is $\beta z\chi$: the electrostatic terms drop out of Eqs.~\eqref{eqS_EL1}-\eqref{eqS_EL2}, and the ions behave as independent Brownian particles between two reflecting walls. With $w_\pm=\mp zx/L$, Eqs.~\eqref{eqS_EL1}-\eqref{eqS_EL2} for the cations reduce to
\begin{equation}
    q_+'=2q_+u_+,\qquad Du_+'=-Du_+^2+\frac{\lambda zx}{L}-c,\qquad u_+(\pm L/2)=0,
\end{equation}
with $c\equiv c_+$. The anions follow from the symmetry $x\to-x$: $q_-(x)=q_+(-x)$, $u_-(x)=-u_+(-x)$, and $c_-=c_+$. The equation for $u_+$ is linearized by the change of variables $u_+=g'/g$. Since $u_+'=g''/g-u_+^2$, we get
\begin{equation}
    -D\,g''+\frac{\lambda zx}{L}\,g=c\,g,\qquad g'(\pm L/2)=0,\qquad q_+=nL\frac{g^2}{\int\dd x\,g^2},
    \label{eqS_thin}
\end{equation}
where the expression of $q_+$ follows from $q_+'/q_+=2g'/g$ and from the normalization $\int\dd x\,q_+=nL$.

Multiplying the equation for $u_+$ by $q_+$, integrating over the cell, and using $\int\dd x\,q_+u_+'=-\int\dd x\,q_+'u_+=-2\int\dd x\,q_+u_+^2$ (the boundary terms vanish since $u_+(\pm L/2)=0$), we get $-D\int\dd x\,q_+u_+^2=\frac{\lambda z}{L}\int\dd x\,x\,q_+-c\,nL$. Adding the similar relation for the anions, $\gamma_0=\lambda\Omega[q]+2nLc$, and Eq.~\eqref{eqS_alpha} gives the scaled cumulant generating function
\begin{equation}
    \alpha(\lambda)=-2nL\,c(\lambda).
\end{equation}

For an arbitrary positive tilt $\lambda>0$, we introduce the length $\ell_\lambda=(DL/\lambda z)^{1/3}$ and the variable $\sigma(x)=(x-cL/\lambda z)/\ell_\lambda$. Eq.~\eqref{eqS_thin} becomes the Airy equation, $\partial_\sigma^2g=\sigma g$, so that $g=A\,\mathrm{Ai}(\sigma)+B\,\mathrm{Bi}(\sigma)$, where $\mathrm{Ai}$ and $\mathrm{Bi}$ are the standard Airy functions \cite{Abramowitz1972} and where the constants $A$ and $B$ are defined up to a common factor, which drops out of $q_+$ and $u_+$. The two boundary conditions $g'(\pm L/2)=0$ give a linear homogeneous system for $(A,B)$, which has a nonzero solution only if its determinant vanishes,
\begin{equation}
    \mathrm{Ai}'(\sigma_-)\mathrm{Bi}'(\sigma_+)-\mathrm{Ai}'(\sigma_+)\mathrm{Bi}'(\sigma_-)=0,\qquad\sigma_\pm=\sigma(\pm L/2),
\end{equation}
and $c$ is the lowest root of this equation.

For large tilts $\ell_\lambda\ll L$, the cations are confined near the wall at $x=-L/2$, in a layer of width $\ell_\lambda$ (and the anions near $x=L/2$): the charge approaches its maximal value, $a_{\max}=znL$ per unit area, reached when all the cations and anions are against opposite walls. The other wall is then irrelevant, $B/A\to0$, and the boundary condition at $x=-L/2$ becomes $\mathrm{Ai}'(\sigma_-)=0$, i.e. $\sigma_-=a_1'$, where $a_1'\simeq-1.01879$ is the first zero of $\mathrm{Ai}'$. This gives $c=-\frac{\lambda z}{2}-\frac{\lambda z}{L}\ell_\lambda a_1'$, hence
\begin{equation}
    \alpha(\lambda)\simeq a_{\max}\lambda-\mathcal{B}\lambda^{2/3},\qquad a_{\max}=znL,\qquad\mathcal{B}=2nL\,|a_1'|\,D^{1/3}(z/L)^{2/3}.
\end{equation}
The first term corresponds to the maximal charge, and the second one to the cost of keeping the ions within a distance $\ell_\lambda$ from the wall. 

\subsection{Thick cells: Debye layers and electroneutral bulk}
\label{SM_thick}

For $\kappa L\gg1$, we use the variational principle~\eqref{eqS_var},  $\alpha=\max_q\{\lambda a[q]-\gamma_0[q]\}$, where $a=\Omega[q]$ is the time-averaged charge per unit area. The optimal profiles consist of two Debye layers at the electrodes and of an electroneutral bulk, which we treat separately: the layers carry the charge, and thus determine $a[q]$, while the bulk determines the cost $\gamma_0[q]$. We introduce the dimensionless electrostatic potential $\psi=\beta z\phi$.
\begin{itemize}
    \item \emph{Electroneutral bulk.} Away from the walls, Poisson's equation reads $q_+-q_-=-2n\psi''/\kappa^2$. Since $\psi$ varies on the scale $L$ in the bulk, $q_+-q_-\sim n/(\kappa L)^2\ll n$: the bulk is electroneutral, $q_\pm=m(x)$, where $m$ is the density of each species, which may vary on the scale $L$. Then $u_\pm=\frac{1}{2}(m'/m\pm\psi')$ [Eq.~\eqref{eqS_u}], and the cost of the bulk is
    \begin{equation}
        \gamma_0^{\rm bulk}=\sum_\pm\int\dd x\,Dm\,u_\pm^2=\frac{D}{2}\int\dd x\left(\frac{m'^2}{m}+m\,\psi'^2\right).
    \end{equation}

    \item \emph{Debye layers.} Within a distance $\kappa^{-1}$ from the walls, $\psi$ varies by an amount of order 1, i.e. $\psi'\sim\kappa$. If $u_\pm$ were of order $\kappa$ there, the cost of the layers would be of order $Dn\kappa^2\times\kappa^{-1}=Dn\kappa$, much larger than the cost of the bulk, of order $Dn/L$. Hence, to leading order, $u_\pm=0$ in the layers: the ions are at local equilibrium, $q_\pm=m_e\ex{\mp(\psi-\psi_e)}$, where $m_e$ and $\psi_e$ are the ion density and the potential at the outer edge of the layer, on the bulk side. The layers are therefore equilibrium diffuse layers next to a charged planar wall, described by the nonlinear Poisson--Boltzmann equation. Their charge follows from a first integral of Poisson's equation: in the layer, $\psi''=(\kappa^2m_e/n)\sinh(\psi-\psi_e)$, and, multiplying by $\psi'$ and integrating from the outer edge, where $\psi'$ is negligible on the scale $\kappa$, $\psi'^2=(4\kappa^2m_e/n)\sinh^2[(\psi-\psi_e)/2]$. With $\Delta\psi=|\psi_{\rm wall}-\psi_e|$ the potential drop across the layer, Gauss' theorem, $a=(\varepsilon/\beta z)|\psi'_{\rm wall}|$, then gives
    \begin{equation}
        a=\frac{4z}{\kappa}\sqrt{n\,m_e}\,\sinh\frac{\Delta\psi}{2},\qquad\text{i.e.}\qquad\Delta\psi=2\,\mathrm{arcsinh}\frac{\kappa a}{4z\sqrt{n\,m_e}}.
        \label{eqS_GC}
    \end{equation}
    Beyond leading order, $u_\pm$, which is continuous at the outer edge of the layers, is of order $1/L$ in the layers, as in the bulk: the cost of the layers is of order $Dn\kappa^{-1}/L^2=Dn/(\kappa L^2)$, smaller than that of the bulk, $Dn/L$, by a factor $1/(\kappa L)$. Therefore, the layers do not contribute to $\gamma_0$ at leading order in $1/(\kappa L)$.
\end{itemize}

 In the bulk, $\psi'$ is not fixed by Poisson's equation and is only constrained by $\int\dd x\,\psi'=-2\Delta\psi$. Minimizing $\frac{D}{2}\int\dd x\,m\psi'^2$ under this constraint gives a uniform current, $m\psi'=-j$, with $j=2\Delta\psi/R$ and $R\equiv\int\dd x/m$, so that this term equals $2D\Delta\psi^2/R$. The SCGF then reads
\begin{equation}
    \alpha(\lambda)=\max_{a,m}\left\{\lambda a-\frac{D}{2}\int\dd x\,\frac{m'^2}{m}-\frac{2D\Delta\psi^2}{R}\right\},
    \label{eqS_thick_var}
\end{equation}
with $\Delta\psi$ given by Eq.~\eqref{eqS_GC}, $m_e=m(\pm L/2)$, and the constraint $\int\dd x\,m=nL$.

 We write $m=\theta^2$, so that $\frac{D}{2}\int m'^2/m=2D\int \theta'^2$, and $\delta R=-2\int\dd x\,\delta \theta/\theta^3$. The variation of Eq.~\eqref{eqS_thick_var} with respect to $\theta$ in the bulk, with a Lagrange multiplier $\nu$ for the constraint $\int \theta^2=nL$, gives
\begin{equation}
    \theta''+k^2\theta=\frac{\mu}{\theta^3},\qquad k^2=\frac{\nu}{2D},\qquad\mu=\frac{\Delta\psi^2}{R^2}.
\end{equation}
This nonlinear equation can be solved in closed form: one checks by substitution that $\theta^2=A\cos^2kx+B\sin^2kx$ is a solution, provided $AB=\mu/k^2$. Its even solutions are thus
\begin{equation}
    m(x)=n\left[p+r\cos(2kx)\right],\qquad n^2k^2(p^2-r^2)=\mu,
\end{equation}
with $A=n(p+r)$ and $B=n(p-r)$. The three parameters $p$, $r$ and $k$ are fixed by three conditions:
\begin{enumerate}
    \item the normalization, $\int\dd x\,m=nL$, i.e. $p+r\,\sin(kL)/(kL)=1$;
    \item the consistency of $\mu$: computing $R=\frac{2}{nk\sqrt{p^2-r^2}}\arctan\left[\sqrt{\frac{p-r}{p+r}}\tan\frac{kL}{2}\right]$, the relation $\Delta\psi=R\sqrt\mu=nk\sqrt{p^2-r^2}\,R$ reads $\arctan\left[\sqrt{\frac{p-r}{p+r}}\tan\frac{kL}{2}\right]=\frac{\Delta\psi}{2}$, with $\Delta\psi$ given by Eq.~\eqref{eqS_GC};
    \item the natural boundary condition at the edges of the layers: $m_e=n(p+r\cos kL)$ is free, and the variation of $\Delta\psi$ with $m_e$ must balance the boundary term of $2D\int \theta'^2$, which gives $-r\sin(kL)\sqrt{m_e/n+[\kappa a/(4zn)]^2}=[\kappa a/(4zn)]\sqrt{p^2-r^2}$.
\end{enumerate}
Finally, the maximization over $a$ gives $\lambda=(4D\Delta\psi/R)\,\partial_a\Delta\psi$, and the cost can be evaluated by multiplying the equation for $\theta$ by $\theta$ and integrating by parts. The SCGF follows in parametric form, as a function of the charge $a$:
\begin{equation}
    \lambda(a)=\frac{2D\kappa k}{z}\,\frac{\sqrt{p^2-r^2}}{\sqrt{m_e/n+[\kappa a/(4zn)]^2}},\qquad\alpha(a)=\lambda a-2Dnk^2L\,(2p-1).
    \label{eqS_thick_param}
\end{equation}
This is the parametric form referred to after Eq.~\eqref{L-eq_thick} of the Letter, and it gives the solid line of Fig.~\ref{L-fig3}(b) of the Letter.

\section{Numerical methods}
\label{SM_num}

\subsection{Numerical resolution of the stationary Euler-Lagrange equations}

We solve Eqs.~\eqref{eqS_EL1}-\eqref{eqS_bc} for a symmetric electrolyte at $V=0$, in units of $L$ for lengths, $n$ for densities, $\kB T/(ze)$ for potentials and $D/L^2$ for rates: $\hat q_\pm=q_\pm/n$, $\psi=\beta z\phi$, $\hat u_\pm=Lu_\pm$, $\hat\chi=\beta zL^2\chi/D$, $\hat c_\pm=L^2c_\pm/D$, $\hat\lambda=\lambda zL^2/D$. With $h_\pm=\ln\hat q_\pm$,
\begin{equation}
    h_\pm'=2\hat u_\pm\mp\psi',\quad\hat u_\pm'=-\hat u_\pm^2\pm\hat u_\pm\psi'\mp\hat\chi\pm\hat\lambda\xi-\hat c_\pm,\quad\psi''=-\frac{(\kappa L)^2}{2}(\hat q_+-\hat q_-),\quad\hat\chi''=-\frac{(\kappa L)^2}{2}(\hat q_+\hat u_+-\hat q_-\hat u_-)',
\end{equation}
with $\hat u_\pm(\pm1/2)=\psi(\pm1/2)=\hat\chi(\pm1/2)=0$ and $\int\hat q_\pm=1$. These equations are solved with a collocation method with adaptive mesh refinement (\texttt{solve\_bvp} of SciPy, relative tolerance $10^{-6}$ to $10^{-7}$). The tilt is either fixed, by continuation in $\hat\lambda$ from the linear-response solution, or, to follow the solutions up to the maximal tilt, where $\hat\lambda(\hat a)$ is not monotonic, the time-averaged charge $\hat a=-\int\dd\xi\,\xi(\hat q_+-\hat q_-)$ is fixed and $\hat\lambda$ is an unknown (the Lagrange multiplier of this constraint). The SCGF is $\alpha=\hat\lambda\hat a-\hat\gamma_0$ (units $Dn/L$). At small $\hat\lambda$, the numerical results reproduce $K_2$, $\rho_m^{(2)}$ and $K_4$ with a relative accuracy better than $10^{-3}$. 


\subsection{Brownian dynamics of charged planes}
\label{SM_bd}

\textbf{Model.} We simulate $N=nL\Acal$ cations and $N$ anions, each represented by an infinite plane of area $\Acal$, parallel to the electrodes, carrying the charge $\pm z$ spread uniformly over its area. The position $x_k$ of plane $k$ (charge $z_k$) obeys
\begin{equation}
    \dot x_k=\beta D\,F_k+\sqrt{2D}\,\eta_k(t),\qquad F_k=-z_k\partial_x\varphi_k(x_k),\qquad\varphi_k(x)=\frac{1}{\Acal}\sum_{j\neq k}z_j\,\mathcal{G}(x,x_j),
\end{equation}
with unit Gaussian white noises $\eta_k$, the Dirichlet Green function $\mathcal{G}$ (grounded electrodes, image charges included), and reflection at $x=\pm L/2$. The densities $\rho_\pm=\Acal^{-1}\sum_{k\in\pm}\delta(x-x_k)$ obey Eq.~\eqref{eqS_spnp} exactly: the force on a plane only depends on its position, so that mean field is exact, and the noise variance is $2D\rho_i/\Acal$. The only approximation of the theory is thus the weak-noise limit. The field of a plane is uniform on each side, so that the force between two planes, $z^2/(2\varepsilon\Acal)$, does not depend on their distance and never diverges. The self-interaction of a plane with its images, of relative order $1/N$, is omitted. The electrode charge is $Q(t)=-\frac{1}{L}\sum_kz_kx_k(t)$. In units $L=D=\beta=z=n=1$, $\Acal=N$ and $\varepsilon=2/(\kappa L)^2$. With the planes sorted, the forces are computed in $\mathcal{O}(N)$ operations per step, and the equations are integrated with the Euler--Maruyama scheme ($\Delta t=\min[10^{-4},\,0.005/(\kappa L)^2]$, small compared with the Debye time), after an equilibration over $L^2/D$; $Q$ is stored as averages over 500 steps, so that its integrals over blocks are exact.

\textbf{Estimators.} The trajectories are cut into blocks of duration $\tau_b$, and $I=\int_{\rm block}Q\,\dd t$. For $\tau_b$ much larger than the relaxation time $\tau_r$ of the charge, the cumulants of $I$ grow as $k_n(\tau_b)\simeq\Acal(K_n\tau_b+B_n)$, and we use $K_n\simeq[k_n(2\tau_b)-k_n(\tau_b)]/(\Acal\tau_b)$, which removes the boundary term $B_n$, with unbiased cumulant estimators and $\tau_b=4\tau_r$ [$\tau_r=L^2/(\pi^2D)$ for $\kappa L<2$, $\tau_r=L/(2D\kappa)+1/(D\kappa^2)$ otherwise]. Error bars are obtained from the scatter between ten segments of each trajectory. Since the excess kurtosis of $I$ is $K_4/(\Acal\tau_bK_2^2)\propto1/N$, the relative error on $K_4$ scales as $N/\sqrt{T}$, where $T$ is the total simulated time, and small values of $N$ are needed.

\textbf{Runs.} For $K_4$, we used $N=1$, 2, 4, 8 for $\kappa L=0.1$, 0.3 and 1; $N=3$, 6, 12 for $\kappa L=3$; $N=5$, 10, 20 for $\kappa L=5$; $N=10$, 20, 40 for $\kappa L=10$, with total simulated times between $3\times10^5$ and $10^7\,L^2/D$ per $(\kappa L,N)$ (585 independent runs). For the variance [Fig.~\ref{L-fig2}(a) of the Letter], whose estimate does not require small $N$, we used $N=500$ for $\kappa L=0.3$, 1, 3 and 10, and $N=1500$ for $\kappa L=30$, with four runs of duration $500\,L^2/D$ ($300\,L^2/D$ for $\kappa L=30$), analyzed in the same way.

\begin{figure}[htbp]
    \centering
    \includegraphics[width=\textwidth]{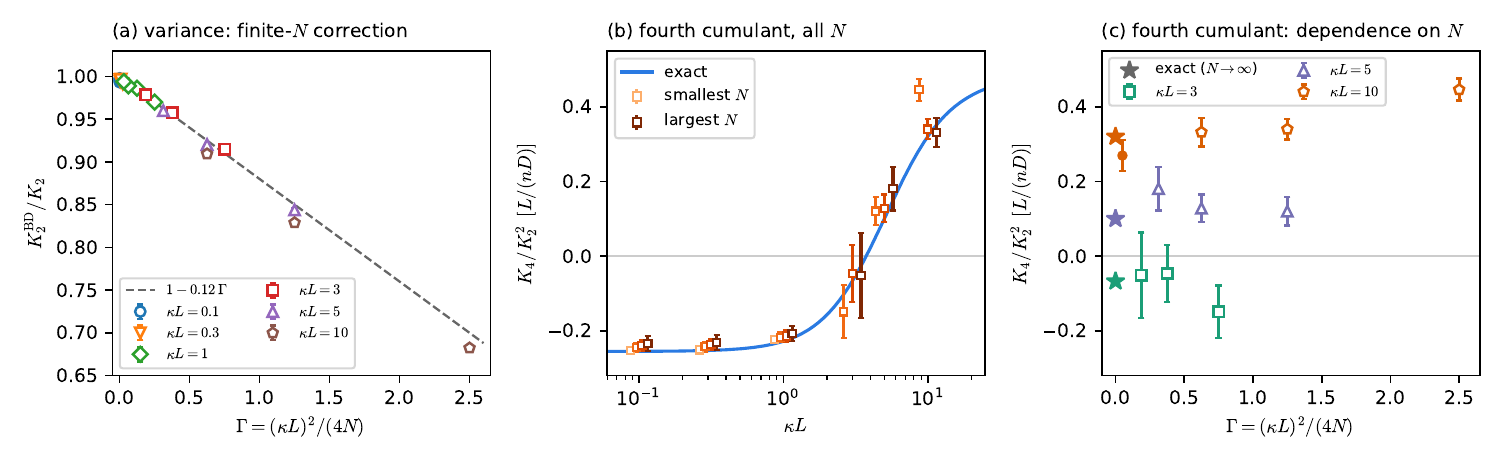}
    \caption{Brownian dynamics of charged planes at small $N$ ($\tau_b=4\tau_r$). (a) Ratio of the measured and exact variances as a function of $\Gamma=(\kappa L)^2/(4N)$; dashed line: $1-0.12\,\Gamma$. (b) $K_4/K_2^2$ as a function of $\kappa L$: exact result and simulations for the different values of $N$ (from light to dark: increasing $N$; points slightly shifted horizontally). (c) $K_4/K_2^2$ as a function of $\Gamma$ for $\kappa L=3$, 5 and 10; stars: exact values ($N\to\infty$); filled circle: extrapolation to $\Gamma=0$ for $\kappa L=10$.}
    \label{figS_bd}
\end{figure}

\textbf{Results.} At large $N$, the measured variances agree with Eq.~\eqref{eqS_K} within error bars [Fig.~\ref{L-fig2}(a) of the Letter]. At small $N$, the finite-$N$ corrections to the variance collapse onto $K_2^{\rm BD}/K_2\simeq1-0.12\,\Gamma$ [Fig.~\ref{figS_bd}(a)], with $\Gamma=(\kappa L)^2/(4N)$ the interaction energy of two planes separated by $L$, in units of $\kB T$. For $\kappa L\leq1$ ($\Gamma\leq1/4$), $K_4/K_2^2$ agrees with Eq.~\eqref{eqS_K4} within 1 to 2 error bars for all $N$ [Fig.~\ref{figS_bd}(b)]. For $\kappa L=3$ and 5, no systematic dependence on $N$ is visible [Fig.~\ref{figS_bd}(c)], and we average over $N$. For $\kappa L=10$, a weighted linear extrapolation in $\Gamma$ gives $0.27\pm0.04$, against $0.32$. The averages ($\kappa L\leq5$) and the extrapolated value ($\kappa L=10$) are those of Fig.~\ref{L-fig2}(b) of the Letter, and confirm the change of sign of $K_4$.

\bibliography{refs}